\documentclass[twocolumn,showpacs,preprintnumbers,amsmath,amssymb,superscriptaddress]{revtex4-2}
\usepackage{graphicx}
\usepackage{subfigure}
\usepackage{adjustbox}
\usepackage{physics}
\usepackage{bm}
\usepackage{color}
\usepackage{braket}
\usepackage{standalone}
\usepackage{multirow}
\usepackage{tikz}
\usepackage{mathrsfs}
\usepackage{dsfont}
\usepackage{amsfonts}
\usepackage[english]{babel}
\usepackage{dcolumn}
\usepackage[T1]{fontenc}
\usepackage{newtxtext}
\usepackage[colorlinks,bookmarks=true,citecolor=blue,linkcolor=red,urlcolor=blue]{hyperref}
\usepackage{chngcntr}

\newcommand{\bea}{\begin{eqnarray}}
\newcommand{\eea}{\end{eqnarray}}

\begin{document}

\title{Composite Fermi Liquids in Moir\'e Flat Bands With High Chern Number}

\author{Hanyun Sun}
\affiliation{Zhejiang Institute of Modern Physics, Zhejiang University, Hangzhou 310058, China}

\author{Jie Wang}
\email{jiewang.phy@pku.edu.cn}
\affiliation{International Center for Quantum Materials, Peking University, Beijing 100871, China}
\affiliation{Beijing Key Laboratory of Quantum Devices, Peking University, Beijing 100871, China}

\author{Zhao Liu}
\email{zhaol@zju.edu.cn}
\affiliation{Zhejiang Institute of Modern Physics, Zhejiang University, Hangzhou 310058, China}
\affiliation{Zhejiang Key Laboratory of Micro-Nano Quantum Chips and Quantum Control, School of Physics, Zhejiang University, Hangzhou 310027, China}
\date{\today}

\begin{abstract} 
The composite Fermi liquid (CFL) is an exotic phase with an emergent Fermi sea despite the absence of Landau quasiparticles. We explore such states at zero external magnetic field in flat bands beyond the conventional Chern number $\mathcal{C}=1$ setting. Using exact diagonalization, we discover a CFL phase in the $\mathcal{C}=2$ conduction band of chiral twisted double bilayer graphene at band filling $\nu=1/4$. The structure factor characteristics and level counting of the low-energy manifold are consistent with a Fermi sea with an emergent internal degree of freedom. The resulting reduced Fermi wave vector provides a concrete manifestation of the Luttinger theorem modified by a high band Chern number. Based on numerical comparison with the conventional quantum Hall bilayer system, we establish a mapping between the observed CFL state in the $\mathcal{C}=2$ band and the pseudospin-singlet CFL in quantum Hall bilayers. Finally, we identify a transition from the CFL to a topologically trivial charge density wave phase driven by the tunable quantum geometry in twisted double bilayer graphene. Our work demonstrates that $\mathcal{C}=2$ moir\'e flat bands offer a promising platform for exploring novel composite fermion phenomena beyond the single-component paradigm.
\end{abstract}

\maketitle

{\it Introduction.} Moir\'e superlattices~\cite{Bistritzer2011Moire,Andrei2021Review,andrei2020graphene,Cao2018Nature1,Cao2018Nature2} provide a highly tunable platform to explore the interplay of strong electronic correlations with quantum geometry and topology of narrow bands, which leads to a variety of exotic correlated phases. A representative example is fractional Chern insulators (FCIs)~\cite{Sun-PhysRevLett.106.236803,Tang-PhysRevLett.106.236802,neupert-PhysRevLett.106.236804,sheng-natcommun.2.389,regnault-PhysRevX.1.021014,Parameswaran2013816,BERGHOLTZ-JModPhysB2013,Liu2024Review}, which are lattice analogues of the fractional quantum Hall (FQH) effect observed in two-dimensional electron gases (2DEGs) penetrated by strong magnetic fields~\cite{Tsui1982FQHE}. 
In recent years, both theoretical studies~\cite{Abouelkomsan2020Paticlehole,Liu2021GateTunable,repellinChernBandsTwisted2020,Ledwith2020FCI,PhysRevResearch.3.L032070,PhysRevB.107.L201109} and experimental observations~\cite{Xie2021FCI,Park2023IQHE,Cai2023FCI,Lu2024FCI,Li2024FCI,li_fci_review} have demonstrated that FCIs can exist in the nearly flat Chern bands in graphene- and transition-metal dichalcogenide (TMD)-based moiré materials at zero external magnetic fields. 

In the context of 2DEGs in strong magnetic fields, Jain's composite fermion theory~\cite{Jain1989CompositeFermion} offers a unified framework to a broad class of FQH states and gapless phases.
A remarkable example is the composite Fermi liquid (CFL) in the half-filled lowest Landau level (LLL). As a non-Fermi liquid phase, the CFL state is characterized by an emergent Fermi sea of CFs~\cite{Jain1989CompositeFermion,Lopez1991,Halperin1993TheoryHalffillLL,Son2015CFDiracParticle,PhysRevB.98.165137,PhysRevB.99.125123,PhysRevLett.122.257203}, leading to anomalous responses in a broad range of experimental probes~\cite{Kang1993,Willett1993,Goldman1994,Smet1996}. The pairing instability in the CFL state gives rise to non-Abelian topological phases~\cite{MOORE1991362}.
Numerical evidence of the CFL phase has been reported in the half-filled LLL~\cite{Geraedts2016HalfFilledLandauLevel}. The zero-field CFL states are also found in the valley-polarized valence band of TMD systems at fillings $\nu=1/2$ and $3/4$~\cite{Dong2023CFLinTMoTe2,Goldman2023CFLinTwistedBilayers}, followed by studies of transitions from zero-field CFL to metallic phases~\cite{Song2024PhaseTransitionQHStates,wang2026universalelectricaltransportcomposite,Abouelkomsan2025QuantumLiquidVanishingDrudeWeight}.

While previous studies of CFLs in the LLL and Chern bands have primarily focused on the case of Chern number $\mathcal{C}=1$, here we instead ask the following important question: can zero-field CFL states also arise in Chern bands with high Chern number? In this Letter, we investigate this possibility using extensive exact diagonalization (ED) in the spin and valley polarized $\mathcal{C}=2$ Chern band of twisted double bilayer graphene (TDBG)~\cite{PhysRevB.99.235406,TDBG-Ashvin,Liu2021GateTunable,Wang2022TwistedMultilayerGraphene,Ledwith2022TwistedMultilayerGraphene}. Although the physical spin and valley degrees of freedom are frozen in our simulations, we find concrete numerical evidence for an effectively multi-component CFL state in this high-Chern-number band. This multi-component nature reduces the Fermi wave vector of the emergent Fermi sea relative to the prediction of the Luttinger theorem applied to a seemingly single-component system. We further examine the stability of the CFL state under variations of the band quantum geometry, and identify a transition to a trivial charge density wave (CDW) state.

{\it Model.} We consider the TDBG formed by two sheets of Bernal stacked bilayer graphene (BLG) twisted by an angle $\theta$ with respect to one another, with the ABAB stacking pattern.
The description of the realistic TDBG involves several phenomenological parameters extracted from first-principle calculations~\cite{BG-MacDonald,TDBG-Ashvin,Liu2021GateTunable}. However, since our aim is to provide a proof-of-principle demonstration of CFL states in $\mathcal{C}=2$ bands, we adopt a simplified model, which contains only the nearest-neighbor hopping $t_0$ in each graphene layer, the vertical tunneling $t_1$ between the two graphene layers within each BLG sheet, and the inter-sublattice tunneling $w_1$ between the two twisted graphene layers in the middle. Under this simplification, the single-particle Hamiltonian possesses the chiral symmetry. We will provide the details in the supplementary material (SM) Sec.~\ref{app::ctdbg}.

For each spin and valley flavor, the chiral TDBG (cTDBG) possesses two exactly flat bands with $\mathcal{C} = \pm 2$ at the magic twist angle determined by $\sin\left(\frac{\theta}{2}\right) = \frac{\sqrt{3}w_1}{4\pi\alpha t_0}$, with $\alpha \approx 0.586$~\cite{TDBG-Oleg,Wang2022TwistedMultilayerGraphene}. These two bands are degenerate but polarized to different sublattices. We split them by a staggered sublattice potential, and focus on the $\mathcal{C}=2$ conduction band at the magic angle. We set $t_0 = 2.61 {\rm eV}$ and $t_1 = 0.361 {\rm eV}$ throughout this work. $w_1$ is treated as a tuning parameter to modulate the Berry curvature $\Omega(\vb*{k})$ and the Fubini-Study metric $g^{ab}(\vb*{k})$ of the conduction band, however, the ideal band condition $g^{ab}(\vb*{k})=\frac{1}{2}\mathcal{I}^{ab}\Omega(\vb*{k}), \Omega(\vb*{k})>0$~\cite{Ledwith2020FCI,IdealBand_Wang,Vortexability,Wang2022TwistedMultilayerGraphene} is always satisfied, where $\mathcal{I}$ is a $2\times 2$ identity matrix. These choices allow us to neglect the bandwidth and isolate the effects of quantum geometry and electron correlation on the stability of many-body states.
To characterize the electron correlation, we consider the two-body interaction 
\begin{equation} \label{projham}
H_{\rm int} = \frac{1}{2A}\sum_{\vb*{q}} V(\vb*{q}) :\rho(\vb*{q})\rho(-\vb*{q}):
\end{equation}
projected to the spin and valley polarized $\mathcal{C}=2$ conduction band, where $A$ is the area of the sample, $\rho(\vb*{q})$ is the projected density operator, and the double colon denotes the normal ordering. We choose the dual-gate screened Coulomb interaction with $V(\vb*{q})=\frac{e^2}{4\pi\epsilon_r\epsilon_0}\frac{\tanh(\abs{\vb*{q}}d)}{\abs{\vb*{q}}}$, where $e$ is the electron charge, $\epsilon_r=4$ is the relative dielectric constant, and $d=10{\rm nm}$ is the gate-to-sample distance.

Our ED calculations are implemented for finite systems with $N_e$ electrons and $N_s$ moir\'e unit cells on the tilted torus spanned by 
${\bm L}_1=n_{11} \vb*{a}_1+n_{12} \vb*{a}_2$ and ${\bm L}_2=n_{21} \vb*{a}_1+n_{22} \vb*{a}_2$, where $\vb*{a}_1=(\sqrt{3}a_M/2,a_M/2)$ and $\vb*{a}_2=(-\sqrt{3}a_M/2,a_M/2)$ are the two primitive moir\'e lattice vectors, with $a_M$ the moir\'e lattice constant. The integers $n_{ij}$ should satisfy $n_{11}n_{22}-n_{12}n_{21}=N_s$, which we choose to make systems as isotropic as possible~\cite{RepellinZ2FTI}. For reasons which will be made clear later, we keep all $n_{ij}$'s even. The band filling factor is defined as $\nu = N_e / N_s$. The many-body momentum $\vb*{K}$ of each eigenstate of the Hamiltonian Eq.~\eqref{projham} can be transformed to an integer $K\in[0,N_s-1]$. The details of tilted samples are given in the SM Sec.~\ref{app::tiltedsample}.

{\it The candidate filling factor.} Before performing ED simulations, we must determine the candidate filling factor at which a CFL state may emerge in a $\mathcal{C}=2$ band. We adopt two complementary approaches to ascertain this filling, both leading to the same conclusion that $\nu=1/4$ is the promising filling.

First, we intuitively view a $\mathcal{C}=2$ band as two stitched layers of $\mathcal{C}=1$ Landau levels (LLs)~\cite{PhysRevLett.107.126803,color-YangLe,Wang2023OriginModelFCI,Dong2023HigherChernBand,rwd7-92z9}. Each layer experiences $N_{\phi}=N_s/2$ magnetic flux quanta, so that the total number of single-particle states matches that in the $\mathcal{C}=2$ band. The formation of the CFL state in LLs requires the absence of any residual magnetic field felt by the CFs. Therefore, if we convert each electron, regardless of its layer index, to the simplest CF by attaching two flux quanta, the residual magnetic field vanishes when $N_e/N_{\phi}=1/2$. This immediately suggests $\nu=N_e/N_s=1/4$ as the candidate filling for the simplest CFL state in the original $\mathcal{C}=2$ band. 

On the other hand, an explicit CF construction in the Hofstadter model under a uniform magnetic field has predicted FCIs at $\nu=\frac{r}{kr|\mathcal{C}|+1}$ in a Chern number $\mathcal{C}$ band~\cite{Moller2015FCIinHofstadterBand}, where $k$ is the number of flux quanta attached to each electron and $r$ denotes the number of fully occupied CF Hofstadter bands of Chern number $\mathcal{C}$. For $k=2$, this filling series converges to $1/(2|\mathcal{C}|)$ in the limit of filling many CF bands, implying that a CFL state may exist at $\nu=1/4$ in the $\mathcal{C}=2$ Hofstadter band, barring any CF pairing instability. We expect that this possibility also exists in general $\mathcal{C}=2$ bands.

\begin{figure}
	\centerline{\includegraphics[width=\linewidth]{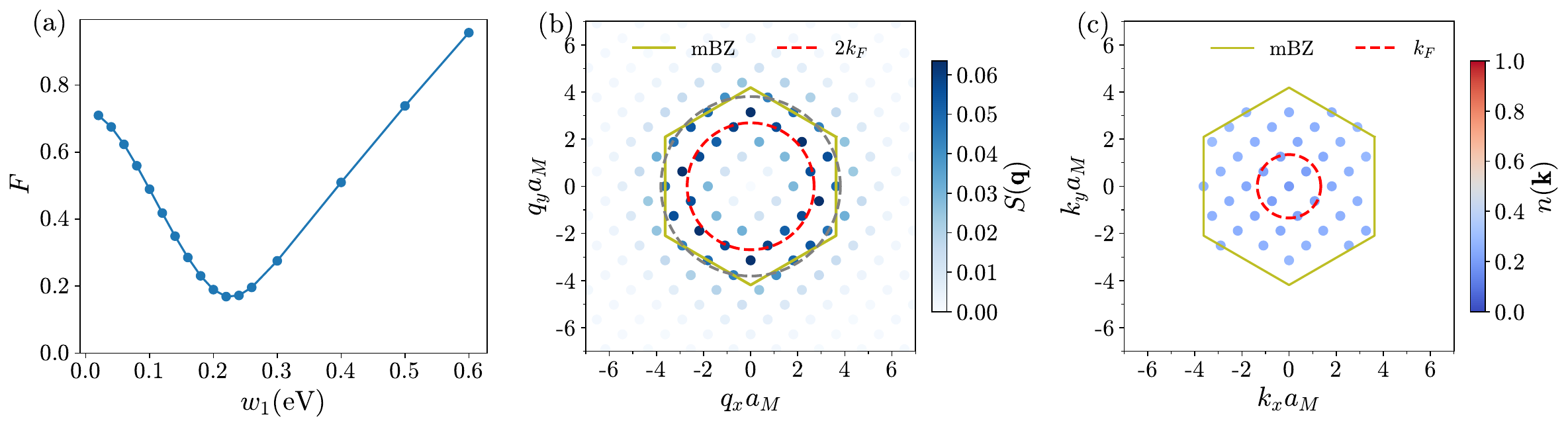}}
	\caption{(a) The Berry curvature variance $F$ as a function of $w_1$. (b) Structure factor $S(\vb*{q})$ for $N_e=10$. The gray and red dashed circles indicate $2k_F$ of a one-component and an effective two-component Fermi sea, respectively. The locations of $S(\vb*{q})$ peaks are closer to the $2k_F$ of an effective two-component Fermi sea. (c) Occupations $n({\vb*{k}})$ in the mBZ for $N_e=10$. Both $S(\vb*{q})$ and $n({\vb*{k}})$ are averaged over the entire ground-state manifold.}
	\label{Fig1}
\end{figure} 

{\it CFL states at $\nu=1/4$: Structure factor and Fermi wavevector.} 
Having identified the candidate filling, we now examine the existence of a CFL state at $\nu = 1/4$ in the $\mathcal{C}=2$ conduction band of cTDBG at the magic angle. Given that a CFL state typically favors nearly uniform quantum geometry~\cite{Dong2023CFLinTMoTe2,Goldman2023CFLinTwistedBilayers}, we first search for the range of model parameter $w_1$ in which the band Berry curvature is relatively uniform across the moir\'e Brillouin zone (mBZ). We quantify the fluctuation of Berry curvature by $F=\sqrt{\langle [\Omega(\vb*{k})-\langle\Omega(\vb*{k})\rangle]^2\rangle}$, where $\langle\cdots\rangle$ is the average over the mBZ. As illustrated in Fig.~\ref{Fig1}(a), $F$ develops a minimum around $w_1 = 0.22{\rm eV}$, therefore we adopt this value of $w_1$ to explore the CFL state.

As a hallmark of non-Fermi liquid, CFL exhibits well-defined Fermi sea without long-lived quasiparticles. As a result, the Fermi surface of a CFL is not measured from the one-particle occupation $\langle n({\bm k})\rangle$, but rather from the density-density correlation function or the structure factor~\cite{Geraedts2016HalfFilledLandauLevel}
\begin{equation}\label{structure-factor}
    S(\vb*{q})=\frac{1}{N_s}(\langle \rho(\vb*{q})\rho(-\vb*{q})\rangle-\langle \rho(\vb*{q})\rangle\langle \rho(-\vb*{q})\rangle).
\end{equation}
Evaluating Eq.~(\ref{structure-factor}) for the ground states in cTDBG obtained by ED, we find $S({\bm q})$ exhibits a pronounced peak near a specific value $q_m$ of $|{\bm q}|$ then fast decays to zero at larger $|{\bm q}|$ [see Fig.~\ref{Fig1}(b) for the result of $N_e=10$], consistent with the presence of an emergent circular Fermi surface with Fermi wavevector $k_F=q_m/2$~\cite{Geraedts2016HalfFilledLandauLevel,PhysRevB.99.125123,Dong2023CFLinTMoTe2}. On the other hand, electron's occupation $n({\bm k})$ exhibits only weak fluctuations around $1/4$ and shows no sharp discontinuity near $k_F$ [Fig.~\ref{Fig1}(c)], ruling out an electronic Fermi liquid. We further employ the Kohn's formula~\cite{Kohn1964TheoryInsulatingState,Abouelkomsan2025QuantumLiquidVanishingDrudeWeight} to calculate the ground-state Drude weight. We find that the Drude weight vanishes (see the SM Sec.~\ref{app::drude}), which also distinguishes the ground state from the Fermi liquid of electrons. The numerical results above strongly point to an emergent Fermi sea composed of non-Landau quasiparticles at $\nu=1/4$ of the $\mathcal{C}=2$ cTDBG band.

For the established CFLs in the LLL or a $\mathcal{C}=1$ Chern band, the emergent Fermi sea of CFs obeys a simple Luttinger-type counting: the fraction of momentum space occupied by CFs, $\pi k_F^2/(2\pi)^2$, equals the real-space electron density $\rho_e$, giving $k_F=\sqrt{4\pi\rho_e}$. It is worth stressing that Luttinger's theorem, which relates the Fermi-surface volume to the quasiparticle density, does not a priori apply to CFs, which are emergent non-Landau quasiparticles. Nevertheless, both experimental measurement~\cite{PhysRevLett.113.196801} and numerical studies~\cite{PhysRevLett.115.186805} have established that the CF Fermi sea in the half-filled LLL indeed satisfies this counting with the electron density, with at most slight deviations away from half filling.

In the putative CFL observed in the $\mathcal{C}=2$ cTDBG band, we find that this counting is modified in a characteristic way: as shown in Fig.~\ref{Fig1}(b), the numerically measured Fermi wavevector is instead consistent with $k_F=\sqrt{4\pi\rho_e/\mathcal{C}}$, reduced by a factor of $\sqrt{2}$ relative to the single-component value. This signal is a strong suggestion of an effective two-component Fermi sea. Concretely, if the constituent particles of the emergent Fermi sea carry two equally populated internal degrees of freedom, denoted as pseudospin $\sigma=\uparrow,\downarrow$ with $\rho_e=\rho_\uparrow+\rho_\downarrow$, and if each flavor individually obeys the conventional counting, then  $k_F^\sigma=\sqrt{4\pi\rho_\sigma}=\sqrt{2\pi\rho_e}$, and the Fermi-sea volume summed over flavors, $\sum_\sigma \pi (k_F^\sigma)^2/(2\pi)^2$, still accounts for the full electron density. The band Chern number thus enters the generalized Luttinger counting of the Fermi sea as an emergent flavor number.

However, this heuristic argument leaves two points unresolved. First, it yields two coincident Fermi seas rather than one. Second, it does not explain the microscopic origin of the internal pseudospin degree of freedom. Below, we settle both points by combining further numerical evidence and analytical reasoning to demonstrate that the putative $\nu=1/4$ CFL observed in the $\mathcal{C}=2$ cTDBG band should be understood as an analog of the pseudospin-singlet CFL in quantum Hall (QH) bilayer in the thermodynamic limit.

{\it Comparison to the CFL in quantum Hall bilayer.} The color-entangled mapping provides a useful way to understand the origin of the pseudospin degree of freedom and the many-body physics in high-Chern-number flatbands~\cite{color-YangLe}. It views a Chern-number-$\mathcal{C}$ band as $\mathcal{C}$ internal sublattice degrees of freedom with unit Chern number, each residing on a $\mathcal{C}$ times enlarged unit cell and all intertwined by the lattice translation operations. As a result, these internal sublattice degrees of freedom play the role of pseudospin, and the many-body physics in high-$\mathcal{C}$ Chern band can be possibly understood from the $\mathcal{C}$-layered QH problem. It is worthy to notice that the decomposition of a Chern-number-$\mathcal{C}$ band into $\mathcal{C}$ components with unit Chern number becomes mathematically exact in the ideal band limit~\cite{Wang2023OriginModelFCI,Dong2023HigherChernBand} (see also SM Sec.~\ref{app::decomposition}). 

The color-entangled mapping naturally invites a comparison between the putative CFL state in cTDBG and those realized in conventional QH bilayers. The latter host a variety of competing CFL phases~\cite{ScarolaCFL,Balram2017FermiWaveVector,Faugno2020TheoreticalPhaseDiagram,PhysRevLett.103.256403}, whose stability is governed by microscopic parameters such as the interlayer separation. Since there is no explicit layer index in the $\mathcal{C}=2$ band, it is natural to consider the QH bilayers with zero layer separation and interlayer tunneling. The $\nu=1/4$ in the $\mathcal{C}=2$ band corresponds to the total filling $\nu_{\rm QH}\equiv N_e/N_\phi=1/2$ in the QH bilayers. In this case, variational calculations~\cite{ScarolaCFL,Faugno2020TheoreticalPhaseDiagram} have found that the layer pseudospin-singlet CFL state  
\begin{equation}\label{spin-singlet-CFL}
    \Psi = \mathcal{P}_{\rm LLL} \left[\Phi^{\{d^\uparrow\}}_{\rm FS}(\{z_i^\uparrow\}) \Phi^{\{d^\downarrow\}}_{\rm FS}(\{z_i^\downarrow\}) \prod_{i<j}(z_i-z_j)^2\right]
\end{equation}
is favored for even $N_e$ with equal number of electrons in each layer. Here $\mathcal{P}_{\rm LLL}$ is the projection operator onto the LLL, and the Jastrow factor binds two magnetic flux quanta to each electron regardless of its layer index, converting it to a CF. $\Phi^{\{d^\sigma\}}_{\rm FS}$ denotes the wavefunction for the CF Fermi sea in an individual layer (pseudospin) $\sigma=\uparrow$ or $\downarrow$, which is parameterized by its own configuration of dipoles ${\bm d}^\sigma$.
The same as momentum quantization, on a finite-size torus dipoles are quantized and constrained by the twisted boundary condition~\cite{PhysRevB.99.125123}:
\begin{eqnarray}
    {\bm d}^\sigma = m{\bm L}_1/N_\sigma + n{\bm L}_2/N_\sigma, \label{dipolequantization}\\
    -({\bm \theta}_\uparrow -{\bm \theta}_\downarrow) = \sum_{i=1}^{N_\uparrow} {\bm d}_i^\uparrow - \sum_{i=1}^{N_\downarrow} {\bm d}_i^\downarrow, \label{dipoletbc}
\end{eqnarray}
where $N_\sigma$ and ${\bm \theta}_\sigma$ are the electron number and twisted boundary condition of the layer $\sigma$, respectively. Physically, dipole represents the displacement vector from the electron and the flux-attachment center. As a fundamental feature of the LLL, the dipole and kinetic momentum of composite fermions are locked via $\bm k^\sigma = \left(\hat{z} \times \bm d^{\sigma}\right) (N_\sigma/N_\phi)/\ell_B^2$, where $\hat{z}$ is the unit normal vector and $\ell_B$ is the magnetic length (see the SM Sec.~\ref{SM:bilayerCFLwf}). Note that the quantization of ${\bm k}^\sigma$ is actually the same for two layers. Eqs.~(\ref{dipolequantization}) and (\ref{dipoletbc}) are most easily seen from an explicit torus form of Eq.~\eqref{spin-singlet-CFL} (see the SM Sec.~\ref{SM:bilayerCFLwf}).

The quantization of dipoles helps to understand the stability of Eq.~\eqref{spin-singlet-CFL} in finite systems and in thermodynamic limit. In finite systems, if the two layers' boundary conditions are identical, they can share identical set of dipole configurations to form a pseudospin-singlet CFL. By contrast, exact singlet state is not allowed if boundary conditions are distinct. However, when approaching the thermodynamic limit, since $L_{1,2}$ scale as $\sqrt{N_\phi}$ and $N_\sigma$ scales as $N_\phi$, the dipole lattice becomes denser and denser. This implies that an approximately identical set of dipoles can be chosen regardless of twisted boundary conditions, hence an approximate singlet CFL state can be formed in the thermodynamic limit. On a finite torus, we find that the cTDBG sample defined by the four integers $n_{ij}$ can be mapped to two QH layers with identical boundary conditions only if all $n_{ij}$ are even (see the SM Sec.~\ref{app::decomposition}). Therefore, we stick with this choice in what follows.

\begin{figure}
	\centerline{\includegraphics[width=\linewidth]{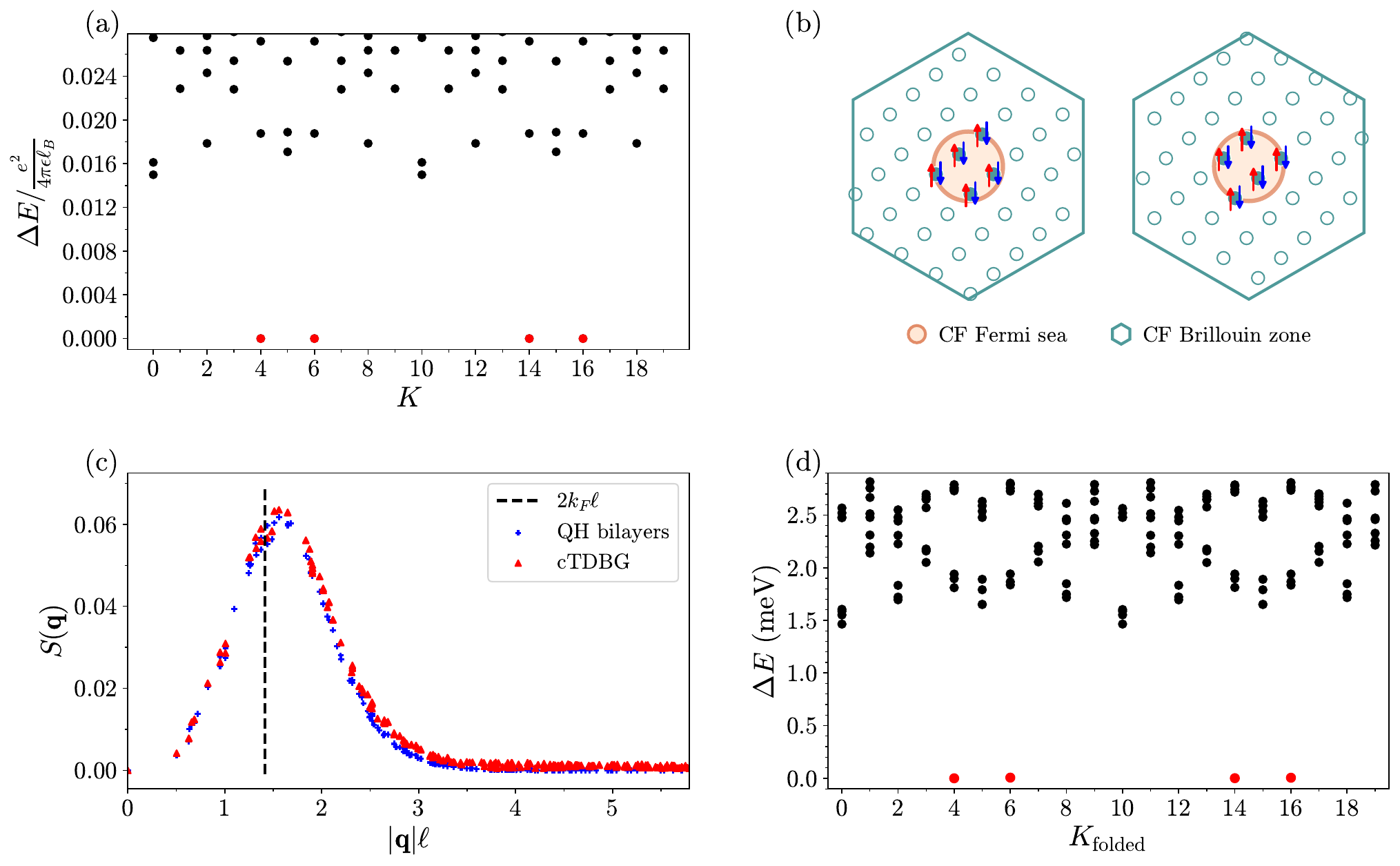}}
	\caption{(a) The low-lying energy spectrum for the QH bilayers with $N_e=10$. The red dots represent the ground-state manifold. $K$ labels the many-body momentum in the Bloch basis of the QH bilayers. (b) The ground-state manifold of $N_e=10$ contains four states. Besides the two-fold center-of-mass translation, there are two in-equivalent CF's Fermi seas. The red and blue arrows indicate the pseudospin-singlets on each CF's momentum site inside the Fermi sea. (c) For $N_e=8$ and $10$, we compare the structure factor $S(\vb*{q})$ of the QH bilayers with the corresponding cTDBG samples. In the horizontal axis, we use $\ell=\ell_0$ for cTDBG and $\ell=\ell_B$ for the QH bilayers. See the SM Sec.~\ref{app::interaction} for the definition of the effective magnetic length $\ell_0$ in cTDBG. In both systems, $S(\vb*{q})$ is averaged over the ground-state manifold. The vertical dashed line indicates $2k_F$, where $k_F=\sqrt{2\pi\rho_e}$. (d) The low-lying energy spectrum (folded to the half mBZ) at $\nu=1/4$ of the cTDBG band for $N_e=10$, where the ground-state manifold is indicated by the red dots. 
    }
	\label{Fig2}
\end{figure}

To explore the connection between Eq.~(\ref{spin-singlet-CFL}) in bilayer QH and the putative CFL state observed in cTDBG, we compare the energy spectra and ground-state structure factors of the two systems.
According to the mapping from cTDBG to QH bilayers, the magnetic unit cell of each QH layer is spanned by $\tilde{\bm a}_1 = 2\bm a_1$ and $\tilde{\bm a}_2 = \bm a_2$, and the BZ is folded from the mBZ of cTDBG to half (see the SM Sec.~\ref{app::decomposition}). The tilted sample of the QH bilayers is parameterized by $\tilde n_{i1} = n_{i1}/2$ and $\tilde n_{i2} = n_{i2}$, so that the sample geometry is identical to that of cTDBG. We set periodic boundary conditions for both QH layers. As for cTDBG, we employ the dual-gate-screened Coulomb potential for the bilayer problem with zero layer separation, so that the bilayer problem possesses the exact SU(2) invariance (see the SM Sec.~\ref{app::interaction}). Performing ED on such QH bilayers, we are able to identify a low-energy manifold for different system sizes, separated from higher levels by a finite-size gap. For even $N_e$, this manifold is in the sector of total layer-pseudospin $S=0$ [Fig.~\ref{Fig2}(a)]. The counting and many-body momenta of states in the low-energy manifold agree with filling up the CF's momentum sites with pseudospin-singlet pairs of non-interacting CFs to form a compact Fermi sea [see Fig.~\ref{Fig2}(b) and the SM Sec.~\ref{app::counting}]. The total structure factor, defined as in Eq.~\eqref{structure-factor} with $\rho({\vb*{q}})=\rho^{\uparrow}(\vb*{q})+\rho^{\downarrow}(\vb*{q})$, shows the $2k_F$-feature, where the Fermi wavevector is consistent with $k_F=\sqrt{2\pi\rho_e}$ [Fig.~\ref{Fig2}(c)]. These results provide strong evidence beyond variational calculations that the layer pseudospin-singlet CFL is indeed the ground state of the SU(2) invariant QH bilayer system of even $N_e$ at $\nu_{\rm QH}=1/2$.

The exact mapping between an ideal band with Chern number $\mathcal{C}$ and $\mathcal{C}$ layers of LLLs, together with the explicit torus model wavefunction of Eq.~(\ref{spin-singlet-CFL}), allows us to construct the corresponding CFL model wavefunction in the $\mathcal{C}=2$ cTDBG band (see the SM Sec.~\ref{SM:bilayerCFLwf}). This construction immediately predicts identical many-body momenta of the layer pseudospin-singlet CFL in QH bilayers and its potential counterpart in cTDBG if one counts the momentum in the enlarged unit cell spanned by $\tilde{\bm a}_{1,2}$. Remarkably, we indeed observe that, the ED spectrum in cTDBG, after being folded into the half BZ, has an exact identical momentum-resolved low-energy structure with the QH bilayers [Figs.~\ref{Fig2}(a), \ref{Fig2}(d), and the SM Sec.~\ref{app::counting}]. Besides the low-energy manifold, the ground-state structure factor in cTDBG also shows excellent agreement with the layer pseudospin-singlet CFL in QH bilayers [Fig.~\ref{Fig2}(c)]. These results clearly indicate the nature of ground states in cTDBG as pseudospin singlet CFL for even $N_e$, where pseudospin refers to the two effective $\mathcal{C}=1$ components in the decomposition of the ideal cTDBG $\mathcal{C}=2$ band. 

Now we briefly discuss some more general cases. For odd $N_e$, we find the low-energy manifold of QH bilayers is in the $S=1/2$ sector. Its counting and momenta can also be predicted by constructing compact CF Fermi seas (see the SM Sec.~\ref{app::counting}). The same counting and momentum (counted in the half BZ) are found in the low-energy spectrum of cTDBG, like in the even $N_e$ case. We expect that in this case the ground state is a CFL, with slightly different Fermi seas in two layers because there is one more electron in one layer than in the other. For some choices of $n_{ij}$, the $\mathcal{C}=2$ ideal band can be mapped to two QH layers with independent, but different boundary conditions. Consequently, the resulting bilayer ground state is no longer an exact SU(2) symmetric CFL at finite size. However, as mentioned above, the SU(2) symmetry can be recovered in the thermodynamic limit as the dipole lattice becomes dense.

\begin{figure}
	\centerline{\includegraphics[width=\linewidth]{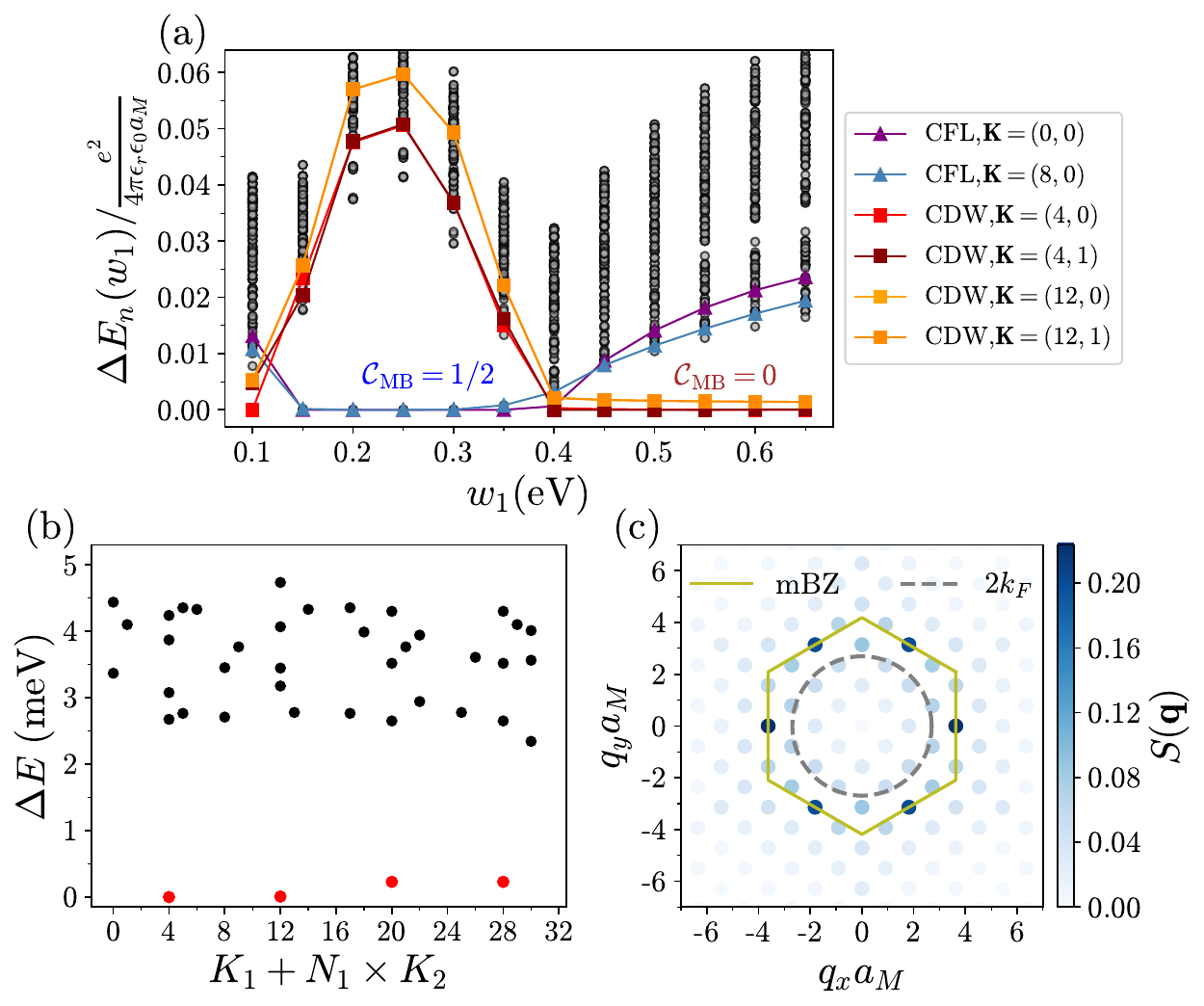}}
	\caption{Evidence of the CFL to CDW transition in cTDBG at $\nu = 1/4$. (a) The rescaled energy spectrum evolves with $w_1$ for $N_e = 8$. Triangular symbols track the ground state in the sector where the CFL emerges, while square symbols follow the sector hosting the CDW state. 
    (b) Energy spectrum for $N_e = 8$ at $w_1 = 0.6$eV. The CDW ground states are marked by red dots.
	(c) Structure factor for the same parameters. Pronounced peaks appear precisely at the three ${\rm M}$ points.}
	\label{Fig3}
\end{figure}

{\em Transition to charge density wave.} 
Our analysis so far has focused on $w_1 = 0.22$eV, where the Berry curvature is nearly uniform and strong evidence of a CFL phase is observed. To explore the stability of the CFL phase against quantum geometric fluctuations, we tune $w_1$ and track the evolution of the ground-state manifold. First of all, the CFL evidence in numerical simulations persists over a wide range of $w_1\in(0.1{\rm eV},0.4{\rm eV})$. However, the finite-size gap separating the CFL manifold from higher levels gradually decays when $w_1$ is tuned away from its optimal value. As shown in Fig.~\ref{Fig3}(a), the gap closes and reopens near $w_1 \approx 0.4$eV, signaling a transition into a distinct phase. Both the momentum sectors and the degeneracy change after the transition.
When the ${\rm M}$ points are accessible in the mBZ, we observe a four-fold degeneracy with momenta ${\bm K} \in \{ \bm{\Gamma}, \mathbf{M}_1, \mathbf{M}_2, \mathbf{M}_3\}$, as shown in Fig.~\ref{Fig3}(b) for $N_e = 8$ at $w_1 = 0.6$eV. The structure factor at the same parameters develops pronounced peaks at the three ${\rm M}$ points [Fig.~\ref{Fig3}(c)]. Therefore, we conclude the CFL phase is replaced by a ${\rm M}$-CDW at large $w_1$. We also observed CDW features for $w_1$ around $0.1$eV, but the energy gap is less clear as in the case of $w_1>0.4$eV.

We also calculate the Hall conductivity $\sigma_H= \mathcal{C}_{\rm MB}e^2/h$ for the ground-state manifold by twisting the boundary conditions~\cite{PhysRevB.31.3372}. We find that $\mathcal{C}_{\rm MB}$ changes from $1/2$ to $0$ at the transition from the CFL phase to the CDW phase. Therefore, unlike in the half-filled $\mathcal{C}=1$ valence band of twisted bilayer MoTe$_2$ where a transition from a CFL phase to a quantum anomalous Hall crystal~\cite{PhysRevB.109.115116,PhysRevLett.133.206503,Hallcrystal_LiangFu,HuiLiuQAHC,PhysRevX.14.041040,PhysRevB.110.205130,dd2d-kk3w} was reported~\cite{Hallcrystal_LiangFu}, the transition in our model occurs between a CFL phase and a topologically trivial CDW phase. This trivial CDW phase is due to depletion of electrons, caused by the effective hole dispersion emerging after the particle-hole transform of the two-body interaction~\cite{Lauchli2013HierarchyOfFractionalChernInsulators}, from the mBZ region where the Berry curvature is concentrated (see the SM Sec.~\ref{app::CDW}). This hole dispersion also strongly breaks the particle-hole symmetry within the $\mathcal{C}=2$ cTDBG conduction band, giving rise to a single-component Fermi liquid of holes at $\nu=3/4$ even when the ground state is a pseudospin-singlet CFL at $\nu=1/4$ (see the SM Sec.~\ref{app::FL}).

{\it Conclusion.} In this work, we have reported a zero-field pseudospin-singlet CFL phase at filling $\nu=1/4$ in the $\mathcal{C}=2$ conduction band of magic-angle cTDBG. This phase is numerically identified through several hallmarks: pronounced structure factor peaks near $|\vb*{q}|\simeq 2k_F$ with $k_F$ renormalized by the Chern number, nearly uniform momentum occupations without a sharp Fermi-liquid discontinuity, and low-energy manifolds whose level counting and momenta match compact Fermi seas. Transport calculations further reveal zero Drude weight and many-body Chern number $\mathcal{C}_{\rm MB}=1/2$. A key observation is that the non-Landau quasiparticles of the emergent Fermi sea carry a pseudospin degree of freedom, which reduces the Fermi wave vector $k_F$ relative to the single-component case. Our findings thus highlight how the band Chern number modifies the Fermi-surface volume counting for non-Landau quasiparticles.

While we find pseudospin-singlet CFLs in both cTDBG and QH bilayers, the origins of their singlet feature are different. For the QH bilayers, there is a physical layer degree of freedom, and layer-singlet is formed to minimize the interaction energy. In the cTDBG, the two $\mathcal{C}=1$ components in the decomposition of the $\mathcal{C}=2$ band breaks the translation symmetry of the lattice, hence a singlet between them is not only favored by the energy minimization, but also required by the translation symmetry of the many-body CFL state.

This work opens up several intriguing directions for future investigation. First, the experimental observation of the zero-field pseudospin-singlet CFL in a $\mathcal{C}=2$ band and diagnostic of its reduced Fermi wave vector by commensurability oscillations~\cite{Goldman2023CFLinTwistedBilayers} would provide a test of the emergent flavor structure. Such experiments may also explore the response of the CFL in a $\mathcal{C}=2$ band to lattice dislocations, which behave like wormholes connecting the two LLL components~\cite{PhysRevX.2.031013}. This potential response is not expected in the conventional QH bilayers. Second, the $\mathcal{C}=2$ CFL reported by us suggests FCI daughter states at $\nu=n/(4n+1)$. The CF pairing induced by the instability of the CF Fermi sea could lead to non-Abelian FCIs at $\nu=1/4$ that are generalizations of the single-component Moore-Read state~\cite{ScarolaCFL}. It would be worthy of studying these states in the future. Finally, building on the observation of zero-field CFL states in exactly flat ideal $\mathcal{C}=2$ bands, it is important to examine their stability beyond the ideal-band limit, especially in realistic materials. We have reported the quantum-geometry driven transition from the CFL state to a trivial CDW in our model. The nontrivial band dispersion, non-ideal quantum geometry, and valley flavors in realistic materials can give rise to richer competing phases, and even other types of CFL phases beyond the pseudospin-singlet one. It is desirable to understand their phase transitions, for example, from the perspectives of transport~\cite{Stern2024TransportProperties}, effective field theory~\cite{PhysRevB.86.075136,Song2024PhaseTransitionQHStates,wang2026universalelectricaltransportcomposite,yue2026electromagneticresponsehalffilledchern}, or a direct construction of CFs experiencing an effective magnetic field~\cite{Lu2024FCICompositeFermionPerspective,hu2026compositefermiontheoryfractional}.

{\it Acknowledgments.} We are grateful for helpful discussions with Ahmed Abouelkomsan, Ajit Balram, Jainendra Jain, and Nicolas Regnault. Z.~L. acknowledges the support by the National Natural Science Foundation of China (Grant No.~12350403 and 12374149). J.~W. acknowledges the support by the National Natural Science Foundation of China (Grant No. 12674196),  the Quantum Science and Technology-National Science and Technology Major Project (Grant No. 2025ZD0300500) and the Fundamental Research Funds for the Central Universities, Peking University.

\bibliography{CFL_HighC.bib}

\onecolumngrid 
\newpage

\appendix 

\counterwithout{equation}{section}

\renewcommand{\theequation}{S\arabic{equation}}  
\renewcommand{\thefigure}{S\arabic{figure}}  
\renewcommand{\thetable}{S\arabic{table}} 
\setcounter{equation}{0} 
\setcounter{figure}{0} 
\setcounter{table}{0}  

\section*{Appendix Overview}
This appendix provides supplementary details for the main text.
\begin{itemize}
  \item Section~\ref{app::ctdbg} presents the chiral twisted double bilayer graphene (cTDBG) model, including its single-particle Hamiltonian and the parameter choices used throughout.
  \item Section~\ref{app::tiltedsample} describes the tilted geometries on the torus and the corresponding momentum quantization.
  \item Section~\ref{app::decomposition} explains the color-entangled mapping between an ideal Chern-number-$\mathcal{C}$ band and $\mathcal{C}$ ideal bands with unit Chern number, and the condition under which the cTDBG sample can be mapped to two quantum Hall (QH) layers with identical boundary conditions.
  \item Section~\ref{SM:bilayerCFLwf} gives the explicit torus model wavefunction of the pseudospin-singlet composite Fermi liquid (CFL) in QH bilayers and the dipole quantization constraints. The CFL model wavefunction in an ideal $\mathcal{C}=2$ band is also constructed.
  \item Section~\ref{app::interaction} specifies the interaction Hamiltonian used for cTDBG and QH bilayers, and defines the effective magnetic length $\ell_0$ in cTDBG.
  \item Section~\ref{app::counting} demonstrates the similar low-energy structure in the spectrum of the $\mathcal{C}=2$ cTDBG band at $\nu=1/4$ and QH bilayers at $\nu_{\rm QH}=1/2$. It also provides the level counting and many-body momentum assignments of the low-energy CFL manifolds for both even and odd electron numbers in QH bilayers based on the construction of compact Fermi seas.
  \item Section~\ref{app::drude} reports the Drude weight calculation in the $\mathcal{C}=2$ cTDBG band at $\nu=1/4$ that distinguishes the CFL from an electronic Fermi liquid.
  \item Section~\ref{app::CDW} discusses the mechanism of the CFL-to-CDW transition observed in the $\mathcal{C}=2$ cTDBG band at $\nu=1/4$ and the role of the effective hole dispersion after particle-hole transformation.
  \item Section~\ref{app::FL} examines particle-hole asymmetry in the $\mathcal{C}=2$ cTDBG band and reports the single-component Fermi liquid of holes at $\nu=3/4$.
\end{itemize}

\section{cTDBG model}
\label{app::ctdbg}
Twisted double bilayer graphene (TDBG) is formed by two AB-stacked bilayer graphene (BLG) sheets twisted relative to each other in the ABAB stacking configuration. We consider a single valley near $\vb*{K}_{+}=\frac{4\pi}{3a}(1,0)$. In the chiral limit, each AB-stacked BLG is described by the single-particle Hamiltonian
\begin{eqnarray}
h({\vb* k})=
\left(
\begin{array}{cccc}
M&\frac{\sqrt{3}}{2}at_0(k_x-ik_y)&0&t_1\\
\frac{\sqrt{3}}{2}at_0(k_x+ik_y)&-M&0&0\\
0&0&M&\frac{\sqrt{3}}{2}at_0(k_x-ik_y)\\
t_1&0&\frac{\sqrt{3}}{2}at_0(k_x+ik_y)&-M
\end{array}\right),
\label{smeq1}
\end{eqnarray}
where $a\approx2.46\text{\AA}$ is the graphene lattice constant. The basis is $(\psi_{A_1},\psi_{B_1},\psi_{A_2},\psi_{B_2})^T$, with $A,B$ labeling sublattices and $1,2$ labeling layers within a BLG sheet. 
Here, $t_0$, $t_1$ denote the $A_1-B_1$, $A_1-B_2$ hopping amplitudes in AB-stacked BLG. Compared with the realistic BLG, we neglect the $B_1 -A_2$ and $B_1 -B_2$ hopping.
Throughout this work, we adopt the parameters $(t_0,t_1)=(2.61,0.361)\text{eV}$.

After twisting the two BLG sheets by an angle $\theta$, the low-energy physics is described within the moir\'e Brillouin zone (mBZ) associated with the $\vb*{K}_+$ valley.
The primitive reciprocal lattice vectors are chosen as
\begin{equation}
{\vb* b}_1=\frac{2\pi}{a_M}\left(\frac{1}{\sqrt{3}},1\right),\quad
{\vb* b}_2=\frac{2\pi}{a_M}\left(-\frac{1}{\sqrt{3}},1\right),
\end{equation}
where $a_M=a/(2\sin\frac{\theta}{2})$ is the moir\'e lattice constant. Defining ${\vb* K}_+^{t/b}=R_{\pm\theta/2}{\vb* K}_+$, with $R_\theta$ denoting a counterclockwise rotation in momentum space, the continuum Hamiltonian of cTDBG takes the form
\begin{eqnarray}
H_0 =  \sum_{\vb*{k}} \psi^{\dagger}_t(\vb*{k}) h_{-\theta/2}(\vb*{k}-{\vb* K}_+^t) \psi_{t}(\vb*{k}) + \sum_{\vb*{k}} \psi^{\dagger}_b(\vb*{k}) h_{\theta/2}(\vb*{k}-{\vb* K}_+^b) \psi_{b}(\vb*{k}) + \sum_{\vb*{k}}\sum_{ j = 0}^2 \big(\psi_{t}^{\dagger}(\vb*{k}-{\vb* q}_0+\vb*{q}_j) T_j \psi_{b}(\vb*{k}) + h.c. \big),  \nonumber\\
\label{smeq2}
\end{eqnarray}
where $\psi_{l=t,b}({\vb*{k}})=(\psi_{A_{1,l}},\psi_{B_{1,l}},\psi_{A_{2,l}},\psi_{B_{2,l}})^T$ denotes the electron operators in the top and bottom BLG sheets, respectively, and $h_\theta(\vb*{k})=h(R_\theta\vb*{k})$.
The momentum transfer vectors are defined as
$\vb*{q}_0=R_{-\theta/2}\vb*{K}_+ - R_{\theta/2}\vb*{K}_+, \vb*{q}_{1,2}=R_{\pm2\pi/3}\vb*{q}_0$.
The moir\'e tunneling matrices are given by
\begin{equation}
T_j=w_1e^{i(2\pi/3)j\sigma_z}\sigma_xe^{-i(2\pi/3)j\sigma_z},
\end{equation}
where $w_1$ is our main tuning parameter in main text, representing the AB tunneling amplitude between the two sheets of BLG.
At the magic angle $\theta=2\sin^{-1}\left(\frac{\sqrt{3}w_1}{4\pi\alpha t_0}\right)$ with $\alpha\approx 0.586$, there are two degenerate exactly flat bands at charge neutrality. 
Such a degeneracy can be lifted by a nonzero staggered sublattice potential $M$ in Eq.~(\ref{smeq1}), which gives $\mathcal{C}=\pm 2$ exactly flat bands below and above charge neutrality. 

For each momentum ${\vb* k}_0$ in the mBZ, we expand the basis momenta as ${\vb* k}={\vb* k}_0+m{\vb* b}_1+n{\vb* b}_2$, with integers $m,n=-N_G,\ldots,N_G$, leading to a Hamiltonian matrix of dimension $8(2N_G+1)^2$.
Diagonalizing this matrix yields the band structure and Bloch wave functions of cTDBG. We choose $N_G=7$ throughout to ensure numerical convergence.

\section{Tilted samples}
\label{app::tiltedsample}
\begin{figure}[b]
	\centerline{\includegraphics[width=0.5\linewidth]{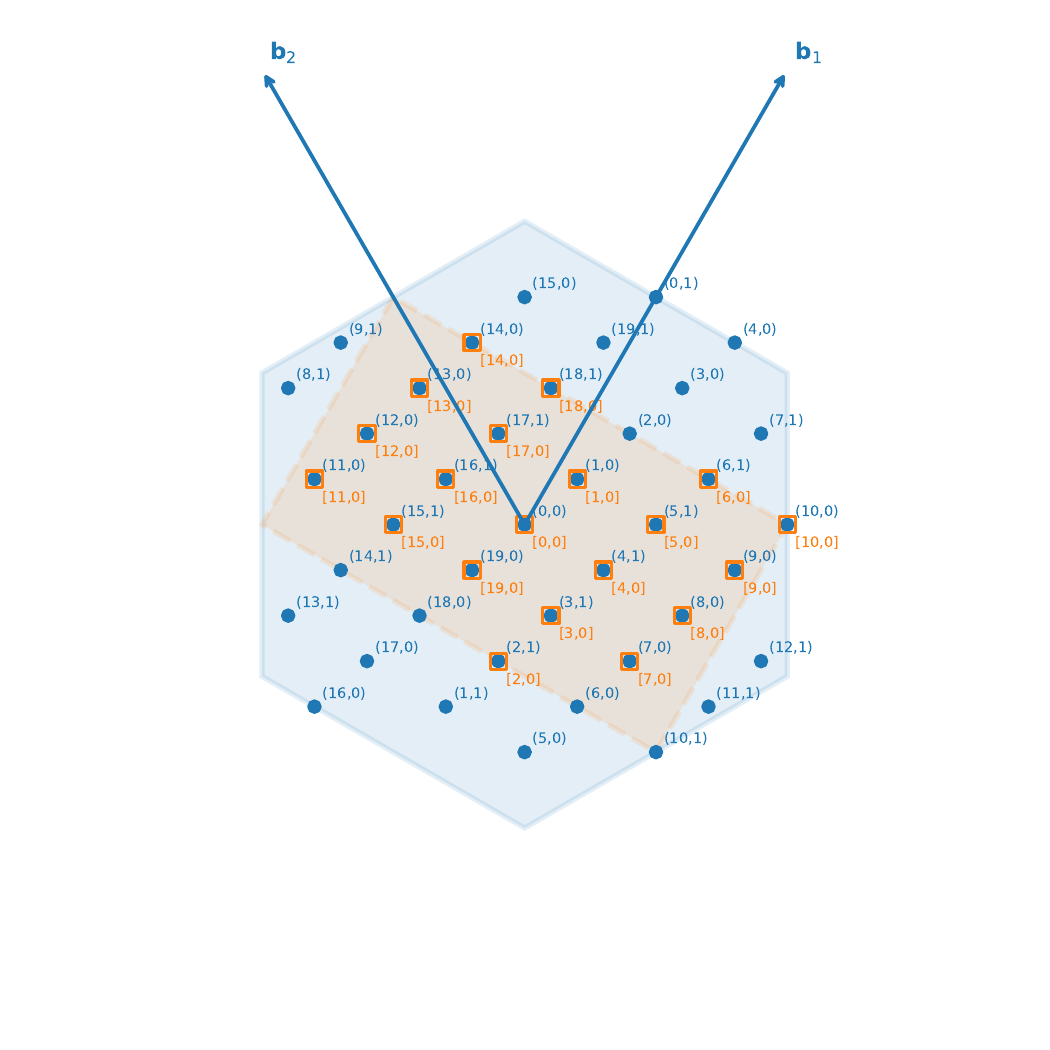}}
	\caption{The mBZ of TDBG (blue hexagon) and the BZ of the QH bilayers (orange rectangle). ${\bm b}_1$ and ${\bm b}_2$ are the primitive reciprocal lattice vectors of TDBG. ${\bm b}_1/2$ and ${\bm b}_2$ are the primitive reciprocal lattice vectors of QH bilayers. The admissible momentum points of the tilted TDBG sample with $(n_{11},n_{12},n_{21},n_{22})=(8,4,2,6)$ and the tilted QH bilayer sample with $(n_{11},n_{12},n_{21},n_{22})=(4,4,1,6)$ are given in the figure, with their respective labeling $p$ and $q$.}
    \label{BZfolding}
\end{figure}

In the numerical study of cTDBG, we adopt tilted samples~\cite{RepellinZ2FTI} to keep the aspect ratio $\kappa$ as close to unity as possible. The periodicity of a tilted sample is determined by two vectors 
\begin{eqnarray}
{\bm L}_1=n_{11} \vb*{a}_1+n_{12} \vb*{a}_2, \quad {\bm L}_2=n_{21} \vb*{a}_1+n_{22} \vb*{a}_2   ,
\end{eqnarray}
where $\vb*{a}_1=(\sqrt{3}a_M/2,a_M/2)$ and $\vb*{a}_2=(-\sqrt{3}a_M/2,a_M/2)$ are the two primitive moir\'e lattice vectors in real space. The integers $n_{ij}$ should satisfy $\abs{n_{11}n_{22}-n_{12}n_{21}}=N_s$, with $N_s$ the number of moir\'e unit cells. We choose $n_{11}n_{22}-n_{12}n_{21}>0$ in this work. The spanning vectors of the admissible momentum points for such a finite system are given by
$\tilde{\bm T}_1$ and $\tilde{\bm T}_2$ satisfying 
\begin{eqnarray}
   \tilde{\bm T}_i \cdot  {\bm L}_j=2\pi\delta_{ij}.
\end{eqnarray} 
The admissible momentum points can be expressed as ${\bm k}=k_1{\bm b}_1+k_2{\bm b}_2$, with 
\begin{align}
    k_1&=\frac{1}{N_s}[(p+\alpha q)n_{22}-q n_{12}] \nonumber\\ 
    k_2&=\frac{1}{N_s}[-(p+\alpha q)n_{21}+q n_{11}].
      \label{allowedk}
\end{align}
The method of determining integers $p$, $q$, and $\alpha$ is given in Ref.~\cite{RepellinZ2FTI}. In particular, we have $(p,q)\in[0,N_1-1]\times[0,N_2-1]$, with $N_1\times N_2=N_s$. Therefore the admissible momentum sites are labeled by two integers $p$ and $q$ (see Fig.~\ref{BZfolding} for an example). For given $N_s$, the choice of $ n_{ij}, N_{1}, N_2$ and $\alpha$ is not unique. In Tab.~\ref{tab:tilted} we list the parameters of the tilted cTDBG samples used in our work. The momentum ${\bm K}=(K_1,K_2)$ of a many-body state can be transformed to an integer $K\equiv K_1+N_1\times K_2$, where $(K_1,K_2)\in[0,N_1-1]\times[0,N_2-1]$ and $K\in[0,N_s-1]$.

\begin{table}
    \centering
    \caption{Parameters of the tilted cTDBG samples used in our work.}
\begin{tabular}{ccccccccc}
    \hline\hline
     $N_s$ & $N_1$ & $N_2$ & $n_{11}$ & $n_{12}$ & $n_{21}$ & $n_{22}$ & $\alpha$ & $\kappa$  \\ 
    \hline\hline
    28 & 14 & 2 & 6 & 4 & 2 & 6 & 3 & 0.87 \\ 
    \hline
    32 & 16 & 2 & 6 & 2 & 2 & 6 & 3 & 0.99 \\ 
    \hline
    36 & 6 & 6 & 6 &0&0&6&0&0.87\\
    \hline
	40 & 20 & 2 & 8 & 4 & 2 & 6 & 4 &0.72\\
    \hline\hline
\end{tabular}
\label{tab:tilted}
\end{table}

For the QH bilayer systems, we choose $2\bm a_1$ and $\bm a_2$ as the primitive vectors spanning the magnetic unit cell. We set periodic boundary conditions for both layers. In this case, each tilted TDBG sample with even $n_{11}$ and $n_{21}$ can be related to a tilted QH bilayer sample labeled by integers $(n_{11}/2,n_{12},n_{21}/2,n_{22})$. The latter has the same aspect ratio and tilt angle of the torus as the former. For a given QH bilayer sample, we can also derive the corresponding $\tilde N_1$, $\tilde N_2$, and $\tilde \alpha$, with $\tilde N_1 \times \tilde N_2=N_s/2$. The BZ of the QH bilayer system is determined by $\bm b_1/2$ and $\bm b_2$, which can be obtained by folding the mBZ of TDBG (Fig.~\ref{BZfolding}). 

\section{Ideal Bloch band wavefunction and its decomposition}
\label{app::decomposition}
\subsection{The ideal band wavefunction}
We now consider Chern number $\mathcal{C} \geq 1$ ideal band. The primitive lattice vectors are $\bm a_1$ and $\bm a_2$. Holomorphicity classifies the ideal band wavefunction to be determined by the Berry curvature distribution and the Chern number~\cite{Wang2023OriginModelFCI,Dong2023HigherChernBand,Liu2025TheoryofGLL}. Importantly, the general form of a single-particle wavefunction of a Chern number $\mathcal{C}$ ideal band is given as follows: its periodic part is a linear superposition of $\mathcal{C}$ periodic parts of lowest Landau level (LLL) Bloch wavefunctions, shifted by lattice vector $\bm a_1$~\cite{Wang2023OriginModelFCI,Dong2023HigherChernBand},
\begin{equation}
    u_{\bm k}(\bm r) = \sum_{\sigma=0}^{\mathcal{C}-1} \mathcal B(\bm r + \sigma \bm a_1) v_{\bm k}(\bm r + \sigma \bm a_1),
\end{equation}
with the quasi-periodicity
\begin{eqnarray}
    \mathcal B(\bm r + \tilde{\bm a}_i) &=& -e^{-\frac{i}{2\mathcal{C}}(\tilde{\bm a}_i\times\bm r)_z} \mathcal B(\bm r),\\
    v_{\bm k}(\bm r+\tilde{\bm a}_i) &=& -e^{+\frac{i}{2\mathcal{C}}(\tilde{\bm a}_i\times\bm r)_z} v_{\bm k}(\bm r).
\end{eqnarray}
where $v_{\bm k}(\bm r)$ is the cell periodic part of the LLL Bloch wavefunction constructed from the modified Weierstrass sigma function~\cite{IdealBand_Wang}, and
we have set the magnetic length $\ell_B^2 = \mathcal{C}$. Compared with the unit cell of the original lattice, the magnetic unit cell of each LLL is enlarged along the $\bm a_1$ direction, such that the primitive magnetic lattice vectors are given by
\begin{equation}
    \tilde{\bm a}_1 = \mathcal{C}\bm a_1,\quad \tilde{\bm a}_2=\bm a_2,
    \label{enlargedMUC}
\end{equation}
which encloses an area of $2\pi \ell_B^2$. Correspondingly, the primitive reciprocal lattice vectors of the LLL are
\begin{equation}
    \tilde{\bm b}_1 = \bm b_1/\mathcal{C}, \quad \tilde{\bm b}_2 = \bm b_2.
\end{equation}

Now we denote the unnormalized decomposed $\mathcal{C}=1$ piece of ideal wavefunction as follows with the standard Bloch translation symmetry,
\begin{equation}
    \phi_{\bm k}(\bm r) = \mathcal B(\bm r) \Phi_{\bm k}(\bm r),\quad \phi_{\bm k}(\bm r + \tilde{\bm a}_i) = e^{i\bm k\cdot\tilde{\bm a}_i} \phi_{\bm k}(\bm r). \label{ConeBlochtranslation}
\end{equation}
Then the unnormalized Bloch function of the Chern number $\mathcal{C}$ ideal band is
\begin{equation}
    \psi_{\bm k}(\bm r) = e^{i\bm k\cdot\bm r} u_{\bm k}(\bm r) = \sum_{\sigma=0}^{\mathcal{C}-1} e^{-i\sigma\bm k\cdot\bm a_1} \phi_{\bm k}(\bm r+\sigma\bm a_1).
\end{equation}
The normalization factor of $\psi_{\bm k}(\bm r) $ in general depends on $\bm k$, which determines the quantum geometric fluctuation.

\subsection{General decomposition}
In this section, we discuss in detail the decomposition of a Chern number $\mathcal{C}>1$ ideal bands into $\mathcal{C}=1$ bands~\cite{Dong2023HigherChernBand}. This is highly relevant to how to construct many-body states in high Chern ideal bands. From the definition of $\psi_{\bm k}$, we have
\begin{equation}
    \psi_{\bm k+\eta\tilde{\bm b}_1}(\bm r) = \sum_{\sigma=0}^{\mathcal{C}-1} e^{-i\sigma(\bm k+\eta\tilde{\bm b}_1)\cdot\bm a_1} \phi_{\bm k+\eta\tilde{\bm b}_1}(\bm r+\sigma\bm a_1), \quad \eta=0,1,\cdots,\mathcal{C}-1.
\end{equation}
Next, using the ${\bm k}$-space translation symmetry of the LLL, we arrive at
\begin{equation}
    \phi_{\bm k+\eta\tilde{\bm b}_1}(\bm r) = \left(-e^{\frac{i\mathcal{C}}{2}(\tilde{\bm b}_1\times\bm k)_z}\right)^{\eta} \phi_{\bm k}(\bm r).
\end{equation}
Combining the above yields
\begin{equation}
    \psi_{\bm k+\eta\tilde{\bm b}_1}(\bm r) = \sum_{\sigma=0}^{\mathcal{C}-1} e^{-i\sigma\bm k\cdot\bm a_1} \left(-e^{-\frac{2\pi i\sigma}{\mathcal{C}}}e^{\frac{i\mathcal{C}}{2}(\tilde{\bm b}_1\times\bm k)_z}\right)^{\eta} \phi_{\bm k}(\bm r+\sigma\bm a_1). \label{decomposition1}
\end{equation}
We introduce $\mathcal{C}-$component color functions,
\begin{eqnarray}
    \langle\bm r|\psi^{(\eta)}_{\bm k}\rangle &=& \psi_{\bm k+\frac{\eta}{\mathcal{C}}\bm b_1}(\bm r), \label{psidecompose}\\
    \langle\bm r|\phi^{(\sigma)}_{\bm k}\rangle &=& e^{-i\sigma\bm k\cdot\bm a_1} \phi_{\bm k}(\bm r + \sigma\bm a_1).
    \label{phidecompose}
\end{eqnarray}
  With the above, Eq.~(\ref{decomposition1}) can be rewritten in short as 
\begin{equation}
    |\psi^{(\eta)}_{\bm k}\rangle = \sum_{\sigma} \mathcal U_{\eta\sigma}(\bm k) |\phi^{(\sigma)}_{\bm k}\rangle,\quad
    \mathcal U_{\eta\sigma}(\bm k) = \left(-e^{i\bm k\cdot\bm a_2/2}e^{-2\pi i\sigma/\mathcal{C}}\right)^\eta. \label{generaldecomposition}\\
\end{equation}
Note that in general $\{|\phi^{(\sigma)}_{\bm k}\rangle\}$ is not an orthonormal basis.

\subsubsection{Real-space translation symmetries}
We consider translation symmetry under enlarged unit cells $\bm r\rightarrow\bm r+\tilde{\bm a}$. Both sides of Eq.~(\ref{generaldecomposition}) are Bloch-symmetric,
\begin{equation}
    \left(\psi^\eta, ~ \phi^\sigma\right)_{\bm k} \rightarrow e^{i\bm k\cdot\tilde{\bm a}_i} \left(\psi^\eta, ~ \phi^\sigma\right)_{\bm k}. \label{spinorbc}
\end{equation}
Then we check the translation symmetry under the original lattice, $\bm r\rightarrow\bm r+\bm{a_i}$. The left hand side transforms trivially when $i=2$ and transforms diagonally as follows when $i=1$,
\begin{equation}
    |\psi^{(\eta)}\rangle \rightarrow e^{i\bm k\cdot\bm a_1} e^{i\frac{2\pi}{\mathcal{C}}\eta} |\psi^{(\eta)}\rangle,
\end{equation}
and the spinor transforms also trivially under $i=2$ and as follows when $i=1$,
\begin{equation}
    |\phi^{(\sigma)}\rangle \rightarrow e^{i\bm k\cdot\bm a_1} |\phi^{(\sigma+1 \mod \mathcal{C} )}\rangle,
\end{equation}
concretely
\begin{eqnarray}
    |\phi^{(\sigma)}\rangle &\rightarrow& e^{i\bm k\cdot\bm a_1} |\phi^{(\sigma+1)}\rangle,\quad \sigma \in [0, \mathcal{C}),\\
    |\phi^{(\sigma)}\rangle &\rightarrow& e^{i\bm k\cdot\bm a_1} |\phi^{(0)}\rangle,\quad \sigma = \mathcal{C},
\end{eqnarray}
where the last identity follows from Eqn.~(\ref{ConeBlochtranslation}) which gives
\begin{equation}
    \langle\bm r|\phi_{\bm k}^{(\mathcal{C}-1)}\rangle \rightarrow e^{-i(\mathcal{C}-1)\bm k\cdot\bm a_1} \phi_{\bm k}(\bm r+\tilde{\bm a}_1) = e^{i\bm k\cdot\bm a_1} \langle\bm r|\phi_{\bm k}^{(0)}\rangle.
\end{equation}
These transformations are consistent with the matrix $\mathcal U_{\eta\sigma}(\bm k)$.

\subsection{Application to the $\mathcal{C}=2$ case}
\subsubsection{The decomposition of $\mathcal{C}=2$ ideal Chern band}
In below, we pay particular attention to the $\mathcal{C}=2$ case. The two $\mathcal{C}=1$ spinors are defined on enlarged cells,
\begin{equation}
    \phi^{(0)}_{\bm k}(\bm r) = \phi_{\bm k}(\bm r),\quad \phi^{(1)}_{\bm k}(\bm r) = e^{-i\bm k\cdot\bm a_1} \phi_{\bm k}(\bm r+\bm a_1).
\end{equation}
The decomposition relation is
\begin{eqnarray}
    \left(\begin{matrix} |\psi_{\bm k}\rangle \\ |\psi_{\bm k+\frac{\bm b_1}{2}}\rangle \end{matrix}\right) &=& \mathcal U_{\bm k} \left(\begin{matrix} |\phi^{(0)}_{\bm k}\rangle \\ |\phi^{(1)}_{\bm k}\rangle \end{matrix}\right),\quad (\mathcal U_{\bm k})_{\eta\sigma} = \left(\begin{matrix} 1 & 1 \\ -e^{\frac{i}{2}\bm k\cdot\bm a_2} & e^{\frac{i}{2}\bm k\cdot\bm a_2} \end{matrix}\right). \label{C2Decomp}
\end{eqnarray}

Under lattice translation $\bm r \rightarrow \bm r+\bm a_1$, the $\phi$-spinor transforms as
\begin{equation}
    \left(\begin{matrix} |\phi^{(0)}_{\bm k}\rangle \\ |\phi^{(1)}_{\bm k}\rangle \end{matrix}\right) \rightarrow e^{i\bm k\cdot\bm a_1} \left(\begin{matrix} 0 & 1 \\ 1 & 0 \end{matrix}\right) \left(\begin{matrix} |\phi^{(0)}_{\bm k}\rangle \\ |\phi^{(1)}_{\bm k}\rangle \end{matrix}\right), \label{decomposition}
\end{equation}
and the $\psi$-spinor transforms as
\begin{equation}
    \left(\begin{matrix} |\psi^{(0)}_{\bm k}\rangle \\ |\psi^{(1)}_{\bm k}\rangle \end{matrix}\right) \rightarrow e^{i\bm k\cdot\bm a_1} \left(\begin{matrix} 1 & 0 \\ 0 & -1 \end{matrix}\right) \left(\begin{matrix} |\psi^{(0)}_{\bm k}\rangle \\ |\psi^{(1)}_{\bm k}\rangle \end{matrix}\right).
\end{equation}
Notice that, under $\bm r \rightarrow \bm r + \tilde{\bm a}_i$, both the $\phi$- and $\psi$-spinors transform as standard Bloch functions with the same Bloch phase [Eq.~(\ref{spinorbc})], meaning that both spinor species and their components share identical boundary conditions in magnetic unit cells.

The decomposition Eq.~(\ref{decomposition}) is preserved under the lattice translations. Its invariance under $\bm r \rightarrow \bm r + \bm a_2$ is obvious. It is also invariant under $\bm r \rightarrow \bm r + \bm a_1$, which implies its translation invariance across magnetic cells as well, because the matrix $\mathcal U_{\bm k}$ obeys
\begin{equation}
    \tau_z \mathcal U_{\bm k} \tau_x = \mathcal U_{\bm k}, \label{decompUa1}
\end{equation}
where $\tau$ is the Pauli matrix in the spinor space. The inverse transformation is given by
\begin{equation}
    \left(\begin{matrix} |\phi^{(0)}_{\bm k}\rangle \\ |\phi^{(1)}_{\bm k}\rangle \end{matrix}\right) = \mathcal U^{-1}_{\bm k} \left(\begin{matrix} |\psi^{(0)}_{\bm k}\rangle \\ |\psi^{(1)}_{\bm k}\rangle \end{matrix}\right),\quad \mathcal U^{-1}_{\bm k} = \frac{1}{2} \left(\begin{matrix} 1 & -e^{-\frac{i}{2}\bm k\cdot\bm a_2} \\ 1 & e^{-\frac{i}{2}\bm k\cdot\bm a_2} \end{matrix}\right). \label{C2DecompInv}
\end{equation}

We find the transformation matrix is invariant under momentum shift along the first direction $\bm k \rightarrow \bm k + \tilde{\bm b}_1$. However, it receives a nontrivial phase when translated along the second direction,
\begin{equation}
    \mathcal U_{\bm k + \tilde{\bm b}_2} = \mathcal U_{\bm k + \bm b_2} = \left(\begin{matrix} 1 & 1 \\ e^{\frac{i}{2}\bm k\cdot\bm a_2} & -e^{\frac{i}{2}\bm k\cdot\bm a_2} \end{matrix}\right) = \tau_z \mathcal U_{\bm k}. \label{decompUb2}
\end{equation}

To summarize, in this section, we reviewed the $\mathcal{C}=2$ ideal band can be decomposed into two $\mathcal{C}=1$ ideal band following Eq.~(\ref{C2DecompInv}). Under real space translations, the decomposition matrix is unchanged, and the decomposition relation is covariant because of Eq.~(\ref{decompUa1}). Under momentum space translation, the decomposition matrix transforms as Eq.~(\ref{decompUb2}).

\subsubsection{Compatibility with finite tilted samples}
For a finite tilted sample, the admissible momentum points are determined by Eq.~(\ref{allowedk}). The decomposition of the $\mathcal{C}=2$ ideal band given in the last section requires ${\bm b}_1/2$ is admissible. Therefore, we need
\begin{eqnarray}
  (p+\alpha q)n_{22}-qn_{12}=N_s/2 \ ({\rm mod} \ N_s),\nonumber\\
  -(p+\alpha q)n_{21}+qn_{11}=0 \ ({\rm mod} \ N_s).
  \label{halfb1}
\end{eqnarray}
Combining $n_{11}n_{22}-n_{12}n_{21}=N_s$, one can find that $n_{11}$ and $n_{21}$ must be even if integer solutions of $p$ and $q$ exist.
Moreover, identical boundary conditions of the two resulting $\mathcal{C}=1$ components after the decomposition further require ${\bm b}_2/2$ is admissible~\cite{Dong2023HigherChernBand}. This means 
\begin{eqnarray}
  (p+\alpha q)n_{22}-qn_{12}=0 \ ({\rm mod} \ N_s),\nonumber\\
  -(p+\alpha q)n_{21}+qn_{11}=N_s/2 \ ({\rm mod} \ N_s).
  \label{halfb2}
\end{eqnarray}
So $n_{12}$ and $n_{22}$ must be even if integer solutions of $p$ and $q$ exist.

Therefore, the four integers $n_{11},n_{12},n_{21},n_{22}$ must be all even if the $\mathcal{C}=2$ ideal band is comparable to the QH bilayers with identical boundary conditions for both layers.

\section{CFL model wavefunctions in QH systems and $\mathcal{C}=2$ ideal band}
\label{SM:bilayerCFLwf}
\subsection{Single-component CFL model wavefunction}
The single-component CFL wavefunction at $\nu=1/q$ filling is parameterized by the set of dipoles $\{\bm d\} = (\bm d_1,\cdots,\bm d_N)$ and center of mass (COM) zeros $\{\bm\alpha\} = (\bm\alpha_1,\cdots,\bm\alpha_p)$. With complex coordinates, its first quantized wavefunction on the torus spanned by ${\bm L}_1$ and ${\bm L}_2$ is given by
\begin{equation}
    \Psi = \det(M) \prod_{i<j} f^{q-2}(z_i-z_j) \prod_{k=1}^{q} f(Z - \alpha_k)
    \label{onecomponentCFL}
\end{equation}
with $z = (x+iy)/\sqrt{2}$ is the convention of complex coordinate used in this work. We use bold letters, such as $\bm L_i$, to denote vectors, and non-bold letters to denote the corresponding complex variables, e.g.\ $L_i = (L_i^x + i L_i^y)/\sqrt{2}$, where $L_i^x$ and $L_i^y$ are the Cartesian components of $\bm L_i$. The matrix $M_{ij}$ is,
\begin{equation}
    M_{ij} = e^{\frac{1}{2q}(z_id_j^*-z_i^*d_j)} \prod_{k\neq i}^{N}f(z_i-z_k-d_j+\bar d),
\end{equation}
where $\bar d$ is a free parameter of the wavefunction. It physically represents the center of mass of dipoles which is a gauge degree of freedom in CFL~\cite{PhysRevB.99.125123}. In the above, $f(z) = \sigma(z)\exp(-|z|^2/2N_\phi)$ is the building block of LLL wavefunctions on the torus. The $\sigma(z)$ is a quasi-periodic elliptic function obeying boundary condition $\sigma(z+L_i) = -\exp[L_i^*(z+L_i/2)/N_\phi]\sigma(z)$. Hence, the quasi-periodicity of $f(z)$ is only a phase factor $f(z+L_i) = -\exp[(L_i^*z-L_iz^*)/2N_\phi]f(z)$~\cite{PhysRevB.99.125123}.

The dipoles $\{d\}$ and COM zeros $\{\alpha\}$ are not independent but constrained by the boundary condition $\theta$; in addition, dipoles are quantized on $N \times N$ grid where $N$ is electron number,
\begin{eqnarray}
    \sum_{k=1}^{q} \alpha_k = \sum_{i=1}^{N} d_i + \theta, \quad d_i \in m\frac{L_1}{N} + n\frac{L_2}{N}. \label{pbc12}
\end{eqnarray}
The above constraints are derived from the boundary condition constraint of individual LLL electrons on the torus geometry. A more detailed explanation can be found, for instance, in Ref.~\cite{PhysRevB.99.125123}.

\subsection{Bilayer CFL model wavefunction} 
We next consider the CFL wavefunction at total filling $\nu=1/q$ in QH bilayers. The total filling $\nu$ splits into layer up and down filling, respectively. They are
\begin{equation}
    \nu = \nu_\uparrow + \nu_\downarrow = \frac{1}{q} = \frac{N}{N_\phi},\quad \nu_\sigma = \frac{N_\sigma}{N_\phi}.
\end{equation}
We also denote the boundary condition for each individual layer as $\theta_\uparrow$ and $\theta_\downarrow$, or $\theta_\sigma$ for short.

In the general case, we allow $N_\uparrow \neq N_\downarrow$ and the boundary conditions of two layers are also not necessarily identical. We propose the torus wavefunction of the partially layer-polarized CFL~\cite{ScarolaCFL,Balram2017FermiWaveVector,Faugno2020TheoreticalPhaseDiagram} to be
\begin{eqnarray}
    \Psi &=& \prod_{\sigma} \left[\det(M^{\sigma}) \prod_{i<j}^{N_\sigma} f^{q-2}(z^\sigma_i - z^\sigma_j)\right] \prod_{i=1}^{N_\uparrow} \prod_{j=1}^{N_\downarrow} f^{q}(z^\uparrow_i - z^\downarrow_j) \prod_{k=1}^{q} f(Z^\uparrow+Z^\downarrow-\alpha_k),\label{sscflwf}
\end{eqnarray}
where
\begin{equation}
    M^{\sigma}_{ij} = e^{\frac{N_\sigma}{2N_\phi}(z^\sigma_id_j^{\sigma*}-z^{\sigma*}_id^\sigma_j)} \prod_{k\neq i}^{N_\sigma}f(z^\sigma_i-z^\sigma_k-d^\sigma_j+\bar d^\sigma), \label{defMbilayer}
\end{equation}
with the boundary conditions derived following same reason as Eq.~\eqref{pbc12},
\begin{equation}
    \sum_{k=1}^{q}\alpha_k = \sum_{i=1}^{N_\sigma} d^\sigma_i + \theta_\sigma,\quad d_i^\sigma \in m\frac{L_1}{N_\sigma} + n\frac{L_2}{N_\sigma}.\label{sscflbcgeneral}
\end{equation}
Two magnetic flux quanta are attached to each electron irrespective of its layer index. The Jastrow factors $\prod_{i=1}^{N_\uparrow} \prod_{j=1}^{N_\downarrow} f^{q}(z^\uparrow_i - z^\downarrow_j)$ couples the electrons in two layers. There is a composite-fermion (CF) Fermi sea in each layer. Eq.~(\ref{sscflwf}) returns to the single-component wavefunction Eq.~(\ref{onecomponentCFL}) if electrons are fully polarized in a single layer. Notice that the dipoles of two layers are constrained by boundary-condition difference,
\begin{equation}
    \sum_{i=1}^{N_\uparrow} d_i^\uparrow - \sum_{i=1}^{N_\downarrow} d_i^\downarrow = -\theta_\uparrow + \theta_\downarrow, \label{bcdifference}
\end{equation}
which implies that tuning the relative boundary condition between two layers may easily destroy such phase due to the violation of Eq.~(\ref{bcdifference}). It is worthy to notice that, following Eq.~\eqref{defMbilayer} particularly the exponential factor, the CF's kinetic momentum in layer $\sigma$ is read off as
\begin{equation}
    \bm k^\sigma = \left(\hat{z} \times \bm d^{\sigma}\right) (N_\sigma/N_\phi)/\ell_B^2, \label{compositefermionmomentum}
\end{equation}
where $\hat{z}$ is the unit vector normal to the 2D plane. As a result, even though the dipoles $\bm d^\sigma$ are quantized on a $N_\sigma \times N_\sigma$ lattice, the corresponding CF momentum of both layers are quantized on a $N_1 \times N_2$ Brillouin zone mesh. This explains the correspondence of the above dipole based wavefunction to the configuration of CF's momentum in Fig.~\ref{CFFS_even} and Fig.~\ref{CFFS_odd}.

We further examine the layer-symmetric case. In this case, we have: (1) the number of particles in each layer must be identical; (2) boundary conditions are identical; (3) the dipole configurations of two layers are also identical:
\begin{equation}
    \{d^\uparrow\} = \{d^\downarrow\} = \{d\},\quad \bar d^\uparrow = \bar d^\downarrow = \bar d.
\end{equation}
Combining the above, the parameters left to describe the layer symmetric CFL are $N_\sigma = N/2$ and $\left(\{d\}, \bar d\right)$. The wavefunction reduces to a layer (pseudospin) singlet CFL~\cite{ScarolaCFL,Balram2017FermiWaveVector,Faugno2020TheoreticalPhaseDiagram} with SU(2) symmetry:
\begin{eqnarray}
    \Psi_{{\rm singlet}} = \prod_{\sigma} \left[\det(M^{\sigma}) \prod_{i<j}^{N/2} f^{q-2}(z^\sigma_i - z^\sigma_j)\right]
     \prod_{i,j=1}^{N/2} f^{q}(z^\uparrow_i - z^\downarrow_j) \prod_{k=1}^{q} f(Z^\uparrow+Z^\downarrow-\alpha_k),\label{sscflbalanced}
\end{eqnarray}
where
\begin{equation}
    M^{\sigma}_{ij} = e^{\frac{1}{4q}(z^\sigma_id_j^{*}-z^{\sigma*}_id_j)} \prod_{k\neq i}^{N/2}f(z^\sigma_i-z^\sigma_k-d_j+\bar d),\nonumber
\end{equation}
and the dipoles are constrained by
\begin{eqnarray}
    \sum_{k=1}^{q} \alpha_k = \sum_{i=1}^{N/2} d_i + \theta, \quad
    d_{i} \in m\frac{L_1}{N/2} + n\frac{L_2}{N/2}.
\end{eqnarray}
For the reason mentioned in Eq.~(\ref{bcdifference}), breaking the symmetry between two layers, such as tuning the boundary condition difference, is expected to easily destroy such phase.

\subsection{Model wavefunction for the $\mathcal{C}=2$ CFL}
We start with the pseudospin-singlet bilayer CFL wavefunction $|\Psi_{{\rm singlet}} \rangle$ in Eq.~(\ref{sscflbalanced}). In the second quantized form, we write its state as
\begin{equation}
    |\Psi_{{\rm singlet}}\rangle = \sum_{\{(\bm k, \sigma)\}} C_{\bm k_1\cdots\bm k_N}^{\sigma_1\cdots\sigma_N} ~ c^\dag_{\bm k_1\sigma_1} \cdots c^\dag_{\bm k_N\sigma_N} |0\rangle, \label{bilayerCFL}
\end{equation}
where $c^\dag_{\bm k \sigma}$ creates an electron in the LLL state of momentum $\bm k$ in layer $\sigma$.

We propose the analog of the pseudospin-singlet CFL wavefunction in an ideal $\mathcal{C}=2$ band as follows. First we replace the layer LLL electron by unnormalized $\phi-$spinor electron, 
\begin{equation}
    c^\dag_{\bm k\sigma} \rightarrow \phi^{\dag}_{\bm k\sigma}, \label{replacectophi}
\end{equation}
where $\phi^{\dag}_{\bm k\sigma}$ creates an electron in the state $|\phi_{\bm k}^{(\sigma)}\rangle$ in Eq.~(\ref{phidecompose}). The resulting new many-body state is precisely the state we proposed for the CFL in $\mathcal{C} = 2$ ideal band,
\begin{eqnarray}
    |\Psi_{\rm singlet}\rangle \rightarrow |\tilde\Psi_{\rm singlet}\rangle
    \sim \sum_{\{(\bm k, \sigma)\}} C_{\bm k_1\cdots\bm k_N}^{\sigma_1\cdots\sigma_N} ~ \phi^\dag_{\bm k_1\sigma_1} \cdots \phi^\dag_{\bm k_N\sigma_N} |0\rangle,
\end{eqnarray}
where $\sim$ means up to a normalization; the normalization is tuned because the spinor basis $\phi^{(\sigma)}_{\bm k}$ are not orthonormal. Their overlap is diagonal for $\bm k$ in the reduced Brillouin zone but not identity in the pseudospin space, and in general states with $\sigma\neq\sigma'$ are not orthogonal: 
\begin{equation}
    \langle\phi^{\sigma}_{\bm k}|\phi^{\sigma'}_{\bm k'}\rangle = \delta_{\bm k\bm k'} A^{\sigma\sigma'}_{\bm k},\quad \bm k,\bm k'\in(\tilde {\bm b}_1, \tilde {\bm b}_2).
\end{equation}
Nevertheless, this non-orthogonality does not hinder us from understanding the CFL physics in ideal $\mathcal{C}=2$ bands based on the decomposed basis.

Next, we transform into the Fock space of the $\mathcal{C}=2$ ideal band by acting the above state by the inverse transformation Eq.~(\ref{C2DecompInv}). We thereby arrive at the key result,
\begin{equation}
    |\tilde\Psi_{\rm singlet}\rangle \sim \sum_{\{(\bm k, \eta)\}} D_{\bm k_1\cdots\bm k_N}^{\eta_1\cdots\eta_N} ~ \psi^\dag_{\bm k_1\eta_1} \cdots \psi^\dag_{\bm k_N\eta_N} |0\rangle, \label{C2CFL}
\end{equation}
where $ \psi^\dag_{\bm k\eta}$ creates an electron in the state $|\psi_{\bm k}^{(\eta)}\rangle$ in Eq.~(\ref{psidecompose}), and
\begin{equation}
    D_{\bm k_1\cdots\bm k_N}^{\eta_1\cdots\eta_N} = \sum_{\{\sigma\}} (\mathcal U^{-1}_{\bm k_1})^{\eta_1}_{\sigma_1} \cdots (\mathcal U^{-1}_{\bm k_N})^{\eta_N}_{\sigma_N} ~ C_{\bm k_1\cdots\bm k_N}^{\sigma_1\cdots\sigma_N}.
\end{equation}
Eq.~(\ref{spinorbc}) indicates that the momentum $\bm k$ labeling the spinor $\phi^{(\sigma)}_{\bm k}$ and the Bloch state $\psi_{\bm k}^{(\eta)}$ are actually defined within the reduced Brillouin zone specified by $(\tilde {\bm b}_1, \tilde {\bm b}_2)$.

The many-body momentum of the bilayer CFL can be read off from Eq.~(\ref{bilayerCFL}). Since the replacement from the bilayer LLL basis to the $\phi-$basis in Eq.~(\ref{replacectophi}) does not alter momentum defined in the reduced Brillouin zone (specified by $\tilde{\bm k} \in \tilde {\bm b}_{1,2}$) and since the decomposition transformation Eq.~(\ref{C2Decomp}) is diagonal in $\tilde{\bm k}$, we expect the final state Eq.~(\ref{C2CFL}) should have identical momentum as the bilayer LLL problem if one counts the momentum in the enlarged magnetic cell $\tilde {\bm a}_{1,2}$. This conclusion should hold for the mapping between any bilayer FQH state and its correspondence in the $\mathcal{C}=2$ ideal band.

\section{Interaction Hamiltonian}
\label{app::interaction}
A two-body interaction projected to a single band can be written as 
\begin{eqnarray}
H_{\rm int}=\frac{1}{2A}\sum_{\bm q}V({\bm q}):\rho({\bm q})\rho(-{\bm q}):=\sum_{{\bm k}_1,\cdots,{\bm k}_4\in{\rm BZ}} V_{{\bm k}_1,\cdots,{\bm k}_4} c^\dagger_{{\bm k}_1}c^\dagger_{{\bm k}_2} c_{{\bm k}_3}c_{{\bm k}_4},
\end{eqnarray}
with
\begin{eqnarray}
V_{{\bm k}_1,\cdots,{\bm k}_4} =\frac{1}{2A}\delta_{{\bm k}_1+{\bm k}_2-{\bm k}_3-{\bm k}_4,\Delta{\bm b}}\sum_{\bm b}V({\bm k}_1-{\bm k}_4-{\bm b}) f^{\bm k_1,\bm k_4}_{\bm b} f^{\bm k_2,\bm k_3}_{ \Delta \bm b-{\bm b}}.
\end{eqnarray}
Both $\bm b$ and $\Delta \bm b$ are reciprocal lattice vectors of the underlying lattice. For cTDBG, the form factor $f^{\bm k,\bm k'}_{\bm b}=\langle u_{{\bm k}}|u_{{\bm k}'+{\bm b}}\rangle$, where $|u_{\bm k}\rangle$ is the band eigenvector obtained from numerical diagonalization of Eq.~(\ref{smeq2}). $|u_{{\bm k}}\rangle$ is given by a column vector $\{u_{{\bm k}}^{\alpha,m{\bm b}_1+n{\bm b}_2}\}$, where $\alpha$ include the layer and sublattice indices, and $m$ and $n$ are the momentum shifts by primitive reciprocal lattice vectors ${\bm b}_{1,2}$ from ${\bm k}$ in the mBZ. We need to impose a gauge choice that $u_{{\bm k}+{\bm b}}^{\alpha,m{\bm b}_1+n{\bm b}_2}=u_{{\bm k}}^{\alpha,m{\bm b}_1+n{\bm b}_2+{\bm b}}$ when computing the form factor. 

For QH bilayers, the interaction Hamiltonian can be written as \begin{equation} \label{bilayerham}
H_{\rm int}^{\rm QH} = \frac{1}{2A}\sum_{\vb*{q}}\sum_{\sigma,\sigma'} V^{\sigma\sigma'}(\vb*{q}) :\rho^{\sigma}(\vb*{q})\rho^{\sigma'}(-\vb*{q}):,
\end{equation}
where $\sigma=\uparrow,\downarrow$ indexes the layer, and $\rho^\sigma(\vb*{q})=\sum_{j} e^{i\vb*{q}\cdot\vb*{R}_j^\sigma}$ is the layer-resolved lowest-Landau-level-projected density operator with $\vb*{R}_j^\sigma$ being the guiding center operator of the $j$th electron in layer $\sigma$. Motivated by the decomposition of the ideal $\mathcal{C}=2$ band, we choose the magnetic unit cell spanned by $2\bm a_1$ and $\bm a_2$ for each layer, with $|2\bm a_1\times \bm a_2|=2\pi\ell_B^2$. 
The second quantization of Eq.~(\ref{bilayerham}) needs the LLL
form factor in the Bloch-like basis. Under the symmetric gauge, we use~\cite{Liu2025TheoryofGLL}
\begin{eqnarray}
    f^{\bm k,\bm k'}_{\bm b}=\eta_{\bm b}e^{\frac{i}{2}[({\bm k}+{\bm k}')\times{\bm b}]_z \ell_B^2}e^{\frac{i}{2}(\bm k \times\bm k')_z \ell_B^2}e^{-\frac{1}{4}|\bm k -\bm k'-\bm b|^2 \ell_B^2},
    \label{LLLf}
\end{eqnarray}
where $\eta_{\bm b}=\pm 1$ if ${\bm b}/2$ is (not) a reciprocal lattice vector. Note that ${\bm b}$ is spanned by ${\bm b}_1/2$ and ${\bm b}_2$ for QH bilayers. Since we have identical LLL in both layers, Eq.~(\ref{LLLf}) is independent of the layer index $\sigma$.

Like for cTDBG, we employ the dual-gate screened Coulomb potential for both the interlayer and intralayer interactions in QH bilayers. The screening length $d$ is chosen so that $d/\ell_B$ in the QH bilayers equals $d/\ell_0$ in cTDBG, where $\ell_0$ is the effective magnetic length in cTDBG. In the absence of an external magnetic field in cTDBG, $\ell_0$ is defined via the double-LLL picture of the ideal $\mathcal{C}=2$ band, wherein the magnetic unit cell of each LLL component encompasses two TDBG unit cells, as shown in Eq.~(\ref{enlargedMUC}). This implies $2\pi\ell_0^2=2A_{\rm uc}$, where $A_{\rm uc}=\frac{\sqrt{3}}{2}a_M^2$ is the unit cell area of TDBG, yielding $d/\ell_0=(2\pi/\sqrt{3})^{1/2} d/a_M$. Because $d=10{\rm nm}$ and $w_1=0.22{\rm eV}$ for cTDBG gives $d/\ell_0\approx 3.07$, we accordingly set $d/\ell_B\approx 3.07$ for the QH bilayers. 

\section{Ground-state degeneracy counting}
\label{app::counting}
\begin{figure}
	\centerline{\includegraphics[width=\linewidth]{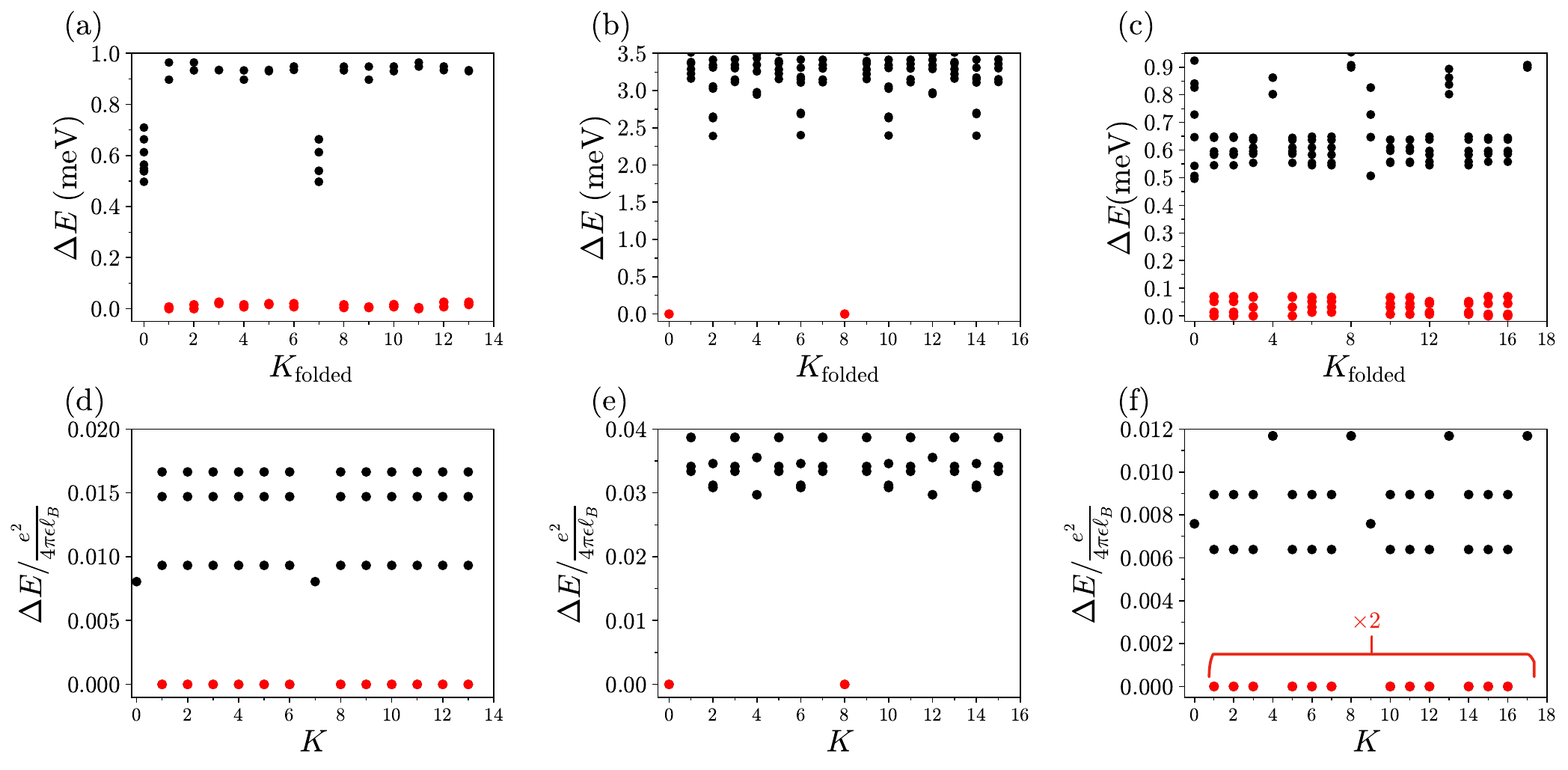}}
	\caption{(a)-(c) Low-lying energy spectra of cTDBG at quarter filling for electron numbers $N_e=7,8,9$, respectively, with $w_1=0.22$ eV. The momenta are counted in the QH-bilayer BZ, which is the half-folded mBZ of cTDBG. The red dots indicate the ground-state manifolds. In each momentum sector of the ground-state manifold, there are two levels in (a), one level in (b), and four levels in (c), giving total degeneracies of 24, 2, and 48 in (a)-(c), respectively.
    (d)-(f) Low-lying energy spectra of the QH bilayers at half filling for $N_e=7,8,9$, respectively. We focus on the $S_z=0$ ($S_z=1/2$) sector for even (odd) $N_e$. The red dots denote the ground-state manifolds. Each red dot represents a single state, except in (f) where each red dot is two-fold degenerate. In (d) and (f), the total degeneracy should be further multiplied by a factor of two due to the degeneracy between $S_z=\pm1/2$ sectors.}   
    \label{GSD789}
\end{figure}

In the main text, we have demonstrated the remarkable similarity between the low-energy spectra in cTDBG and in the QH bilayers for $N_e=10$ electrons. Here we further show the low-energy spectra of both cTDBG and the QH bilayers for $N_e=7,8,9$. For the latter, we focus on the $S_z=0$ ($S_z=1/2$) sector if $N_e$ is even (odd), where $2S_z=N_{e,\uparrow}-N_{e,\downarrow}$. For a given tilted cTDBG sample labeled by $(n_{11},n_{12},n_{21},n_{22})$, the tilted QH bilayer sample is labeled by $(n_{11}/2,n_{12},n_{21}/2,n_{22})$, reflecting the enlarged unit cell of the latter in the ${\bm a_1}$ direction. The admissible momenta of CFs are identical in both cases. For all cTDBG samples listed in Tab.~\ref{tab:tilted}, the low-energy structure (both momenta and counting) of QH bilayers agrees with that of cTDBG folded to the reduced BZ spanned by $\bm b_1/2$ and $\bm b_2$ (Fig.~\ref{GSD789}). 

\begin{figure}
	\centerline{\includegraphics[width=0.6\linewidth]{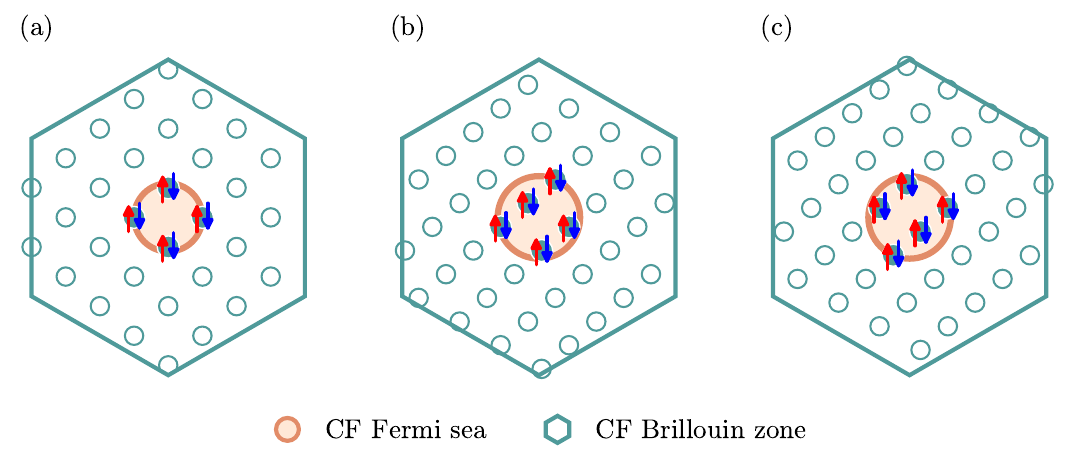}}
	\caption{CF Fermi sea configurations in the QH bilayers for (a) $N_e=8$, and (b)-(c) $N_e=10$. There is a pseudospin-singlet pair of CFs on each CF's momentum site in the Fermi sea. Because the two layers have identical CF's admissible momentum sites, Fermi seas and Brillouin zones, we use the same color for them. The radius of the Fermi circle is the largest distance between an occupied momentum site and the center of all occupied momentum sites.}             
    \label{CFFS_even}
\end{figure}

In the main text, we have also shown the correspondence between the configurations of compact CF Fermi seas and the counting in the ground-state manifold for QH bilayers with $N_e=10$. In the following, we will demonstrate this correspondence for other system sizes. For even $N_e$, the ground states are in the $S_z=0$ sector with $N_\uparrow=N_\downarrow$, so the CF Fermi seas are the same in two layers. We assume that the CF dispersion increases quadratically with the distance from the center of the Fermi sea. We therefore fill up the momentum sites with pseudospin-singlet pairs of non-interacting CFs and count the most compact configurations that minimize the sum of the squared distances of the CFs from the Fermi-sea center. For $N_e=8$, we are able to identify a unique maximally compact CF Fermi sea configuration, shown in Fig.~\ref{CFFS_even}(a). The four pseudospin-singlet pairs occupy the four corners of a rhombus that minimizes the total squared distance from the center of the Fermi sea. Taking into account the two-fold COM degeneracy, this leads to a two-fold ground-state degeneracy as shown in Fig.~\ref{GSD789}(e).

\begin{figure}
	\centerline{\includegraphics[width=0.8\linewidth]{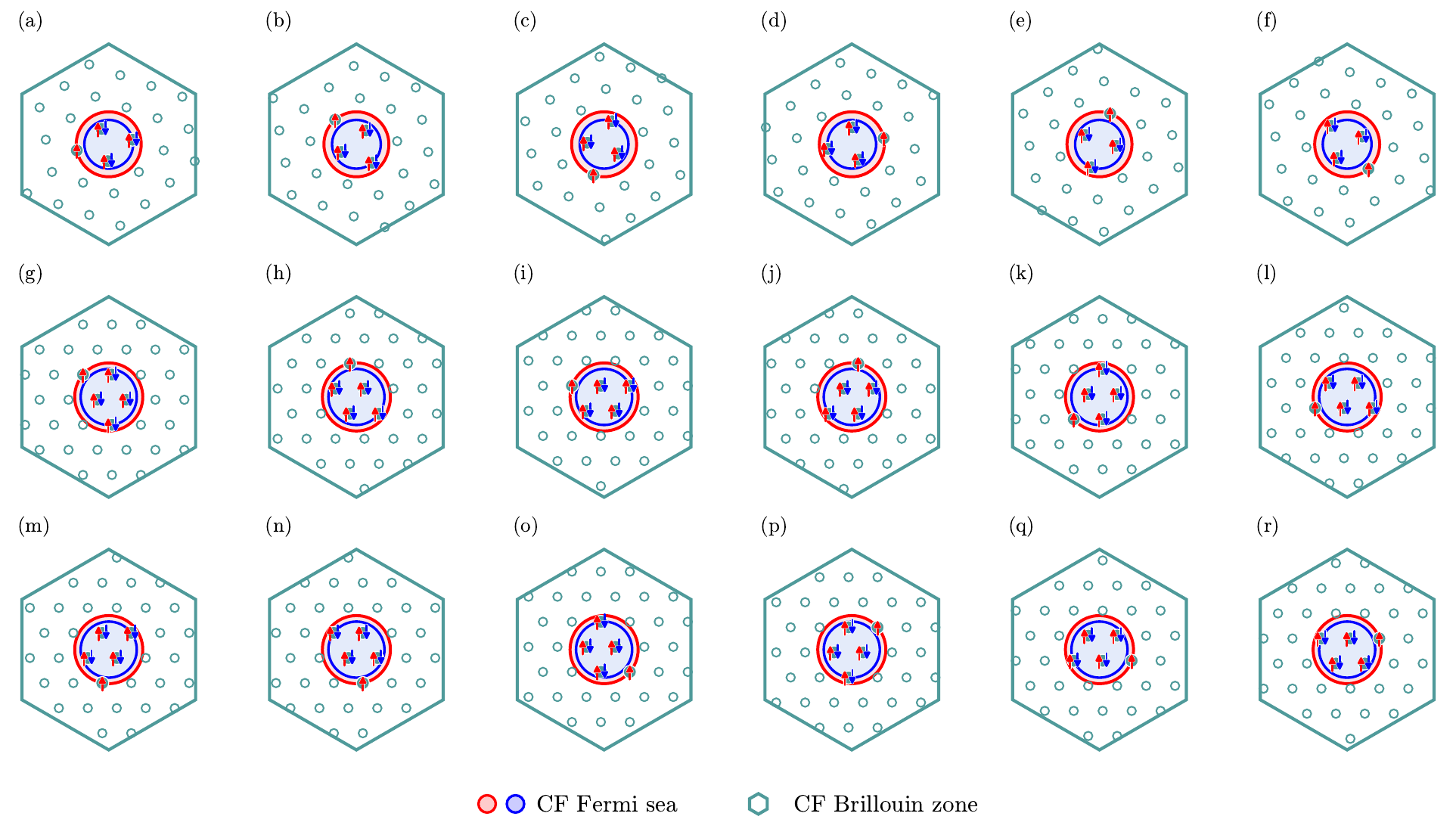}}
	\caption{CF Fermi sea configurations in the QH bilayers for (a)-(f) $N_e=7$, and (g)-(r) $N_e=9$. We consider the $S_z=1/2$ sector. We use red and blue to distinguish the Fermi seas in two layers, which are closer to each other with increasing system size. The radius of each Fermi circle is the largest distance between an occupied momentum site in the corresponding layer and the center of all occupied momentum sites.} 
    \label{CFFS_odd}
\end{figure}

For odd $N_e$, the numerical ground states are in the $S=1/2$ sector, so $N_\uparrow= N_\downarrow\pm 1$. In this case, we minimize the total squared distance of all occupied momentum sites in both layers to their common center. For $N_e=7$, we identify six maximally compact configurations [Figs.~\ref{CFFS_odd}(a)-(f)]. Combined with the two-fold center-of-mass (COM) degeneracy and the additional two-fold $S_z=\pm 1/2$ degeneracy, this naturally accounts for the 24-fold ground-state manifold observed in ED [Fig.~\ref{GSD789}(d)]. For $N_e=9$, we find 12 distinct CF Fermi sea configurations, as illustrated in Figs.~\ref{CFFS_odd}(g)-(r). Combining with the two-fold COM degeneracy and the two-fold $S_z=\pm 1/2$ degeneracy, we get 48-fold degeneracy, matching the ED observation in Fig.~\ref{GSD789}(f). The Fermi seas of two layers are different for odd $N_e$, however, their difference will vanish in the thermodynamic limit. We find the condition $\sum_{i=1}^{N_\uparrow} d_i^\uparrow =\sum_{i=1}^{N_\downarrow} d_i^\downarrow$ is approximately satisfied by the configurations in Fig.~\ref{CFFS_odd}.

We can also directly predict the many-body momenta of the ground states from the compact Fermi sea.
For example, consider the case of $10$ electrons, with five electrons in each layer. One of the most compact intra-layer configurations [Fig.~\ref{CFFS_even}(b)] is the set of five momenta $[3,0]$, $[4,0]$, $[1,0]$, $[0,0]$, and $[19,0]$ (see Fig.~\ref{BZfolding} for the label of momentum in the folded BZ). Together, the two layers yield a ground state in the many-body momentum sector
$K=(3+4+1+0+19)\times 2 \bmod 20=14$. Translating the COM of this configuration toward $[17,0]$ produces a degenerate ground state in sector $[4,0]$. Similarly, the other most compact configuration [Fig.~\ref{CFFS_even}(c)], composed of $[16,0]$, $[17,0]$, $[1,0]$, $[0,0]$, and $[19,0]$, yields a ground-state momentum in sector $[6,0]$, while its COM translation gives a degenerate ground state in sector $[16,0]$. These states account for the four-fold degenerate ground-state manifold shown in Fig.~\ref{Fig2}(a) of the main text. The analysis for other electron numbers are similar. The predictions match our ED results.

\section{Drude weight computation}
\label{app::drude}
For a generic clean system in the low-frequency regime, the longitudinal conductivity may assume the singular form $\sigma_{xx}(\omega) = D[\delta(\omega) + i/(\pi \omega)]$, where $D$ is the Drude weight measuring the charge stiffness of the system. The Drude weight is nonzero for the Fermi liquid of electrons, but vanishes for the $\nu=1/2$ CFL phase in the LLL, consistent with the theoretical prediction $\sigma_{xx}(\omega)\propto i\omega$ for the latter~\cite{Stern2024TransportProperties,Abouelkomsan2025QuantumLiquidVanishingDrudeWeight}.

Based on Kohn's theory, the Drude weight is obtained from the sensitivity of the many-body ground-state energy to a twist of the boundary conditions. For a finite torus with periodicity vectors ${\bm L}_1$ and ${\bm L}_2$, we impose
\begin{equation}
    \Psi(\ldots,{\bm r}_j+{\bm L}_i,\ldots)=e^{i\phi_i}\Psi(\ldots,{\bm r}_j,\ldots),
    \qquad i=1,2,
\end{equation}
where $\phi_i\in[0,2\pi)$ is the boundary flux inserted along ${\bm L}_i$. 
Let $\tilde {\bm T}_i$ denote the reciprocal vectors of the finite torus, defined by $\tilde {\bm T}_i\cdot{\bm L}_j=2\pi\delta_{ij}$. The flux insertion $\bm \phi$ shifts the allowed single-particle momenta according to
\begin{equation}
    {\bm k}\longrightarrow {\bm k}({\bm \phi})
    ={\bm k}+\sum_{i=1,2}\frac{\phi_i}{2\pi}\tilde {\bm T}_i .
    \label{flux_insertion}
\end{equation}
At each twist, we recompute the projected interaction matrix elements using the Bloch wave functions at the shifted momenta and diagonalize the resulting many-body Hamiltonian.

\begin{figure}[t]
    \centering
    \includegraphics[width=\textwidth]{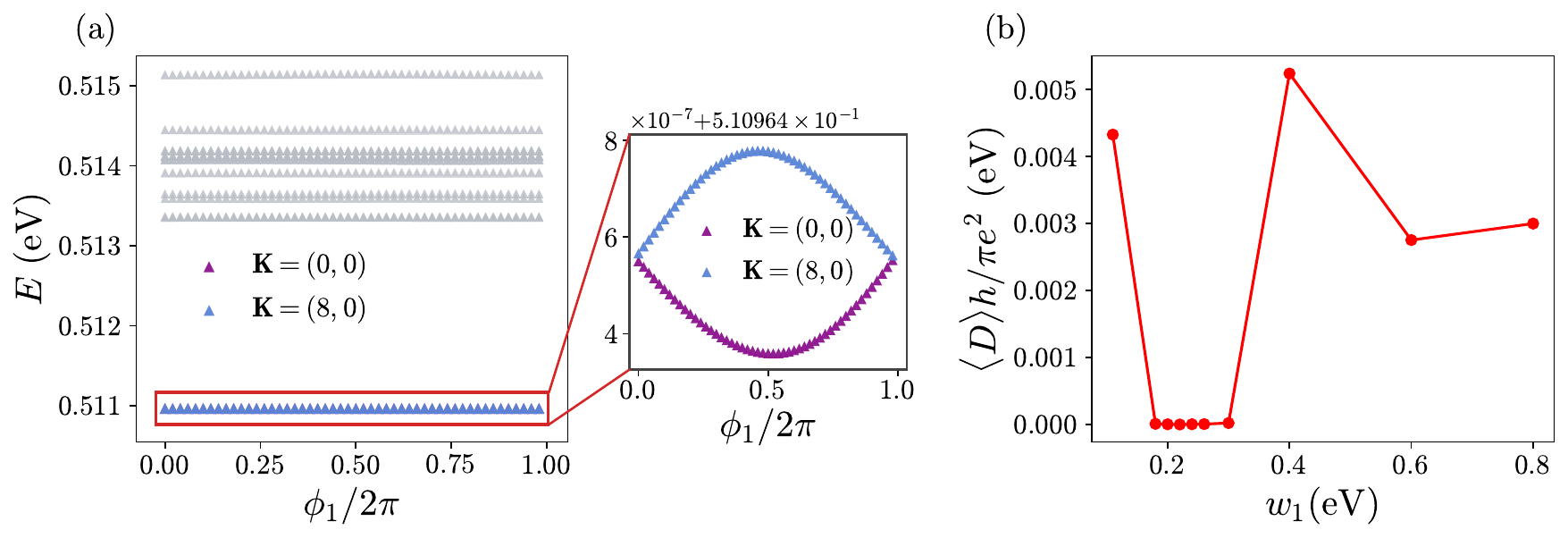}
    \caption{(a) Spectral flow of the low-energy states for cTDBG at $w_1=0.22$eV and $N_e=8$ as a function of the twist $\phi_1$. We fix $\phi_2=0$. The inset magnifies the two lowest states in the $\bm K=(0,0)$ and $(8,0)$ momentum sectors.
                (b) Drude weight as a function of $w_1$ for cTDBG at $N_e=8$.}
    \label{SpecFlow}
\end{figure}

Following Kohn's prescription, the Drude weight in direction $i$ is
\begin{equation}
    D(\phi_i)=\frac{\pi e^2}{h}
    \frac{\partial^2 E_G({\bm \phi})}{\partial\phi_i^2},
    \label{drude_weight}
\end{equation}
where $E_G({\bm \phi})$ is the ground-state energy at specific boundary conditions. 
In the following, we describe how we obtain the boundary condition-averaged quantity when varying one flux, denoted by $\phi_i$, while holding the other one fixed. The relevant average can be written as
\begin{equation}
    \langle D\rangle=\frac{1}{2\pi}\int_0^{2\pi}D(\phi_i)\,d\phi_i
    =\frac{e^2}{2h}\int_0^{2\pi}
    \frac{\partial^2 E_G(\phi_i)}{\partial\phi_i^2}\,d\phi_i,
    \label{drude_average}
\end{equation}
If the ground-state energy branch is smooth over the full periodic interval, the integral in Eq.~(\ref{drude_average}) would vanish because the first derivative has the same value at the two ends of one period. 
A contribution can arise only when the lowest-energy envelope has cusps, namely, when the state defining the ground state changes at a level crossing.
We locate all such crossing points $\{\phi_p\}$, including a crossing at the identified endpoints when present, and divide the flux interval into smooth pieces bounded by consecutive cusps. On each piece $\mathcal{I}_\ell$, the numerical energies are fitted to a quadratic form,
\begin{equation}
    E_G(\phi_i)\big|_{\mathcal{I}_\ell}
    \simeq a_\ell\phi_i^2+b_\ell\phi_i+c_\ell,
    \qquad
    \frac{\partial E_G}{\partial\phi_i}\bigg|_{\mathcal{I}_\ell}
    \simeq 2a_\ell\phi_i+b_\ell.
    \label{quadratic-fit}
\end{equation}
The integral of the second derivative can then be reduced to the jumps of the first derivative at the cusps,
\begin{equation}
    \int_0^{2\pi}\frac{\partial^2E_G(\phi_i)}{\partial\phi_i^2}\,d\phi_i
    =\sum_p\left[
    \left.\frac{\partial E_G}{\partial\phi_i}\right|_{\phi_p^-}
    -\left.\frac{\partial E_G}{\partial\phi_i}\right|_{\phi_p^+}
    \right],
    \label{cusp_sum}
\end{equation}
where $\phi_p^-$ and $\phi_p^+$ indicate approaching the cusp from the left and right, respectively. 
For example, as shown in Fig.~\ref{SpecFlow}(a) at the periodic endpoint, the left derivative is taken from the interval approaching $2\pi$ and the right derivative from the interval leaving $0$. 
We obtain these one-sided derivatives from the quadratic fits on the adjacent smooth pieces and substitute them into Eq.~(\ref{cusp_sum}). 
We find out for cTDBG that zero Drude weight occurs between $w_1=0.18$eV and $w_1=0.3$eV [Fig.~\ref{SpecFlow}(b)], consistent with the CFL region with many-body Chern number $\mathcal{C}_{\rm MB}=1/2$ in the main text. While numerically computing the Drude weight, we always use the lowest energy in the CFL manifold.

\section{Transition to a trial CDW state}
\label{app::CDW}
\begin{figure}
	\centerline{\includegraphics[width=0.7\linewidth]{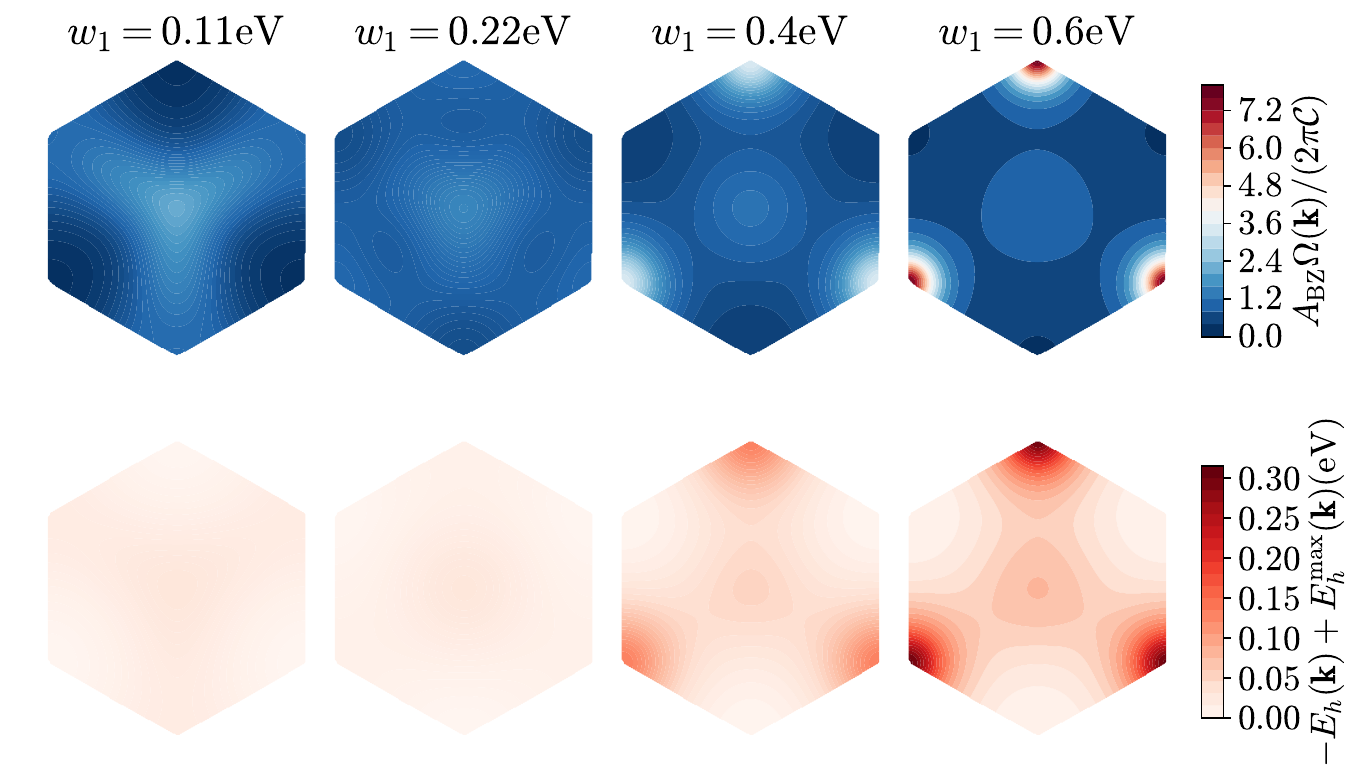}}
	\caption{For different values of $w_1$ ranging from $0.11$eV to $0.6$eV, we show the normalized Berry curvature $\frac{A_{\rm BZ}}{2\pi\mathcal{C}}\Omega(\vb*{k})$ of the $\mathcal{C}=2$ cTDBG band (top panels) and the shifted interaction-induced hole dispersion $-E_h(\vb*{k})+\max[E_h(\vb*{k})]$ (bottom panels).}
	\label{Fig4}
\end{figure}

In the main text, we report the transition from the CFL to a trivial CDW state when $w_1$ is increased. We attribute the formation of this trivial CDW to the combined effect of an effective hole dispersion and the band Berry curvature. The particle-hole transformation of a two-body interaction $H=\sum_{\vb*{k}_1,\vb*{k}_2,\vb*{k}_3,\vb*{k}_4} V_{\vb*{k}_1\vb*{k}_2\vb*{k}_3\vb*{k}_4}c^\dagger_{\vb*{k}_1}c^\dagger_{\vb*{k}_2}c_{\vb*{k}_3}c_{\vb*{k}_4}$ gives rise to a one-body term $\sum_{\vb*{k}} E_h({\vb*{k}})n_h(\vb*{k})$ of holes, where $E_h({\vb*{k}})=\sum_{\vb*{k}'}(V_{\vb*{k}'\vb*{k}\vb*{k}'\vb*{k}}+V_{\vb*{k}\vb*{k}'\vb*{k}\vb*{k}'}-V_{\vb*{k}\vb*{k}'\vb*{k}'\vb*{k}}-V_{\vb*{k}'\vb*{k}\vb*{k}\vb*{k}'})$ is the effective hole dispersion~\cite{Lauchli2013HierarchyOfFractionalChernInsulators}. 
At large $w_1$, the Berry curvature is concentrated near the ${\rm K}$ points of the mBZ (Fig.~\ref{Fig4}). Notably, the shifted-hole dispersion develops sharp peaks also near the ${\rm K}$ points, tending to expel electrons from this region (Fig.~\ref{Fig4}). As electrons cannot experience the Berry curvature, a topologically trivial CDW order is naturally favored. 

\section{Fermi liquid at $\nu=3/4$}
\label{app::FL}

\begin{figure}[htbp]
	\centerline{\includegraphics[width=0.7\linewidth]{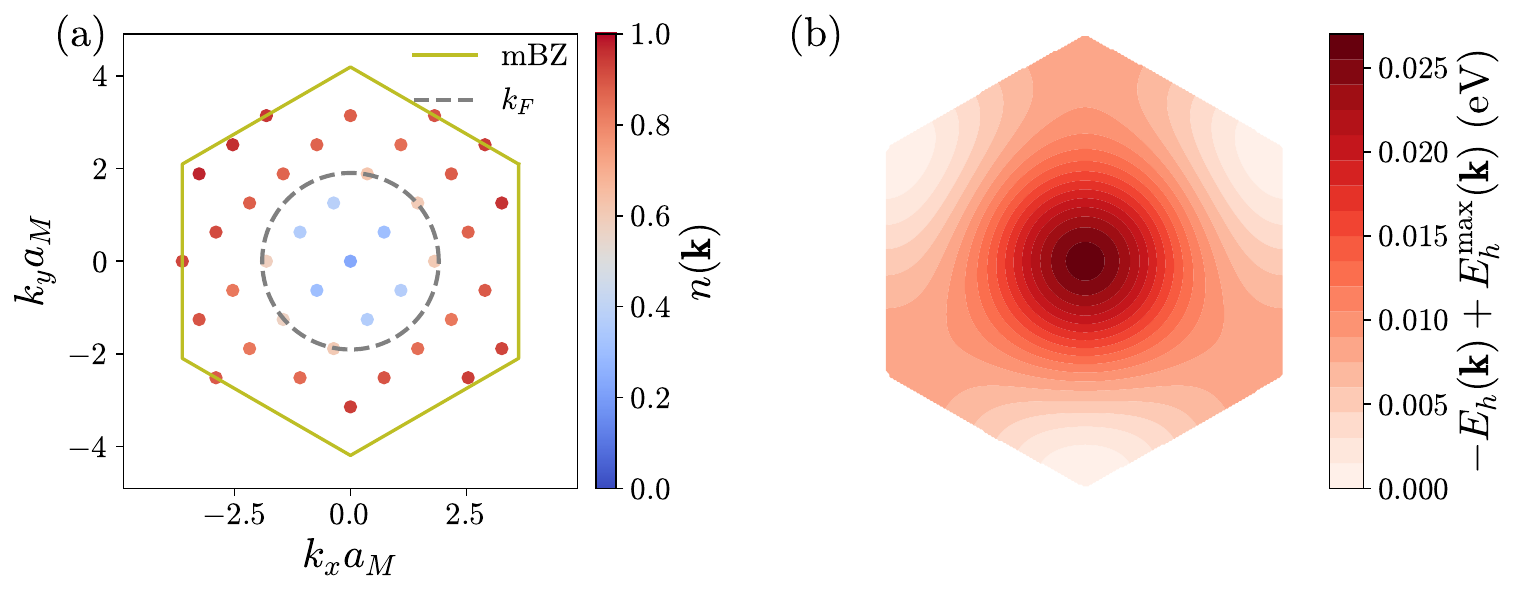}}
	\caption{(a) Occupations $n({\vb*{k}})$ in the moir\'e Brillouin zone for cTDBG with $N_e=30,N_s=40,w_1=0.22$eV. (b) Shifted interaction-induced hole dispersion $-E_h(\vb*{k})+\max[E_h(\vb*{k})]$ of the cTDBG conduction band with $w_1=0.22$eV, where $E_h(\vb*{k})$ is the effective hole dispersion generated by interactions. }             
    \label{threequarter}
\end{figure}

Fixing $w_1=0.22$eV, we observe Fermi-liquid-like behavior in cTDBG at filling $\nu=3/4$, rather than the ``composite-hole'' liquid that one might have anticipated. As shown in Fig.~\ref{threequarter}(a), a well-defined single-component Fermi surface of holes emerges with hole Fermi wave vector $k_F=\sqrt{4\pi\rho_h}$, where $\rho_h$ is the density of holes. 
This behavior can be understood from the effective hole dispersion shown in Fig.~\ref{threequarter}(b), which dominates the physics at this filling and causes the electron occupation to closely follow the hole dispersion.

\end{document}